\documentclass[a4paper,11pt]{article}
\pdfoutput=1
\usepackage{jheppub}
\usepackage{placeins}
\usepackage{graphicx}
\usepackage{xcolor, graphics}
\usepackage{amsmath,amssymb,amsfonts}
\usepackage{mathtools}
\usepackage{acronym}
\usepackage{mathrsfs}
\usepackage{units}
\usepackage{enumerate}
\usepackage{etoolbox}
\usepackage{float,slashed}
\usepackage{enumitem}
\usepackage{booktabs}
\usepackage[compat=1.1.0]{tikz-feynman}
\usepackage{tikz}
\tikzfeynmanset{warn luatex=false}
\def\beq{\begin{equation}\begin{aligned}}
\def\eeq{\end{aligned}\end{equation}}

\begin{document}

\author[1]{Bhaskar Das,}
\author[1]{Sagnik Mukherjee,}
\author[1,2]{and James Unwin}
\affiliation[1]{Department of Physics,  University of Illinois Chicago, Chicago, IL 60607, USA.}
\affiliation[2]{Rudolf Peierls Centre for Theoretical Physics, University of Oxford, OX1 3NP, UK.}

\title{Topological Freeze-in of Dark Matter}


\abstract{
A confining dark sector can carry an exactly conserved topological `Skyrme' current which measures dark baryon number. Gauging the Skyrme current gives rise to the topological portal, and the dark sector can be connected to the Standard Model via kinetic mixing of the $Z'$ with the hypercharge gauge boson, leading to a mass dimension seven portal operator of the form $Z'\partial \chi\partial \chi\partial \chi$. We highlight that such an operator construction is ideal for realizing a high-dimensional UV freeze-in scenario, which we call \emph{topological freeze-in}.  If the mass of the $Z'$ mediator is sufficiently large compared to the highest temperature of the Standard Model thermal bath ($m_{Z'}\gg T_{\rm Max}$) that the mediator can be integrated out, this presents a compelling example of a dimension nine freeze-in operator. Notably, if reheating is not instantaneous, then the dark matter abundance produced via such high-dimensional operators can be significantly enhanced compared to the instantaneous approximation. Another desirable feature of this topological portal is that the dark matter is automatically stabilised by the unbroken dark flavour symmetry without the need for ad hoc stabilizing symmetries. Topological freeze-in therefore provides a unified framework in which the portal, dark matter stability, and the interactions responsible for freeze-in all originate from the same underlying confining gauge theory.}

\maketitle


\vspace{10mm}

\section{Introduction}
\label{S1}

It is quite plausible that the dark sector, like the visible sector, is a confining gauge theory. In this case the low energy states are composite, and the operators via which they couple to the Standard Model must be non-renormalizable in the IR. In particular, a dark SU($N_{c,D}$) gauge theory with $N_f$ dark quarks $Q^i$, confining and breaking chiral symmetry in the IR, will lead to a set of dark pions $\chi^a$. Further, if the dark sector gauge group is extended to SU($N_{c,D}$)$\times$U(1) with a $Z'$ vector boson, this leads to a \emph{topological portal} \cite{Davighi:2025awm} (see also \cite{Davighi:2024zip}).

In the ultraviolet (UV), $Z'$ couples to the dark-quark baryon current. Below confinement, this current is represented by the Skyrme current  \cite{Skyrme:1961vq,Witten:1983tw,Witten:1983tx}
\beq
j^\mu_{B} = \frac{1}{24\pi^2}\epsilon^{\mu\nu\alpha\beta}
{\rm Tr}\left[(U^\dagger\partial_\nu U)(U^\dagger\partial_\alpha U)
(U^\dagger\partial_\beta U)\right],
\label{eq:skyrme}
\eeq
where $U=\exp(2i\chi^at^a/f_\chi)$ and $f_\chi$ is the dark pion decay constant. Expanding this operator in the pion fields, the portal is given by
\beq
\mathcal L \supset \frac{g_X}{f_\chi^3}\epsilon^{\mu\nu\alpha\beta}
f^{abc} Z'_\mu \partial_\nu\chi^a \partial_\alpha\chi^b \partial_\beta\chi^c .
\label{eq:dim7}
\eeq
In the IR, below the confinement scale, the dark baryon number is associated to the topological winding number of the pion field configuration.
While the dark pions $\chi$ carry no baryon number, the lightest dark pion is stable because it carries a conserved dark flavour charge. This is analogous to the fact that the charged pions of QCD would be stable in the absence of the weak interactions. Moreover, the topological portal does not spoil this, since it couples to dark baryon number, which is a flavour singlet. It was recently highlighted that this topological portal is a viable operator for realizing dark matter freeze-out via semi-annihilations  \cite{Davighi:2025awm}. Here, we consider an alternative dark matter scenario in which the $\chi$ fields freeze-in \cite{Hall:2009bx} via the topological portal of Eq.~(\ref{eq:dim7}). Specifically, we highlight that this scenario is well motivated and provides compelling examples of UV freeze-in \cite{Elahi:2014fsa} via a portal of mass dimension 7 or 9.

The freeze-in mechanism \cite{Hall:2009bx} provides an attractive alternative to the conventional thermal freeze-out paradigm for explaining the cosmological dark matter abundance. In order for freeze-in to establish the relic abundance it is required that the production rate is low such that dark matter does not thermalise with the Standard Model bath. From this perspective, UV freeze-in  \cite{Elahi:2014fsa}, in which the two sectors are connected only via non-renormalizable operators, is particularly attractive as higher-dimensional operators are generically suppressed, and the theory does not rely on unexplained small couplings. Moreover, the topological portal of Eq.~(\ref{eq:dim7}) is intrinsically non-renormalizable  at low energy, with the scale $\Lambda_\chi\sim4\pi f_\chi$ defining a cutoff to the effective field theory (EFT).

The relic abundance of dark matter produced via UV freeze-in depends on the mass dimension of the operator and the highest temperatures of the thermal bath. In particular, assuming usual inflationary reheating, in which the Universe is initially matter dominated prior to the inflaton decay and reheating terminates at a temperature $T_{\rm rh}\simeq\sqrt{\Gamma_\phi M_{\rm Pl}}$ (for $\Gamma_\phi$ the inflaton width), then for an operator of mass dimension $4+n$ the freeze-in yield scales typically as $Y_{\rm FI}\propto M_{\rm Pl}T_{\rm rh}^{2n-1}/\Lambda^{2n}$ \cite{Elahi:2014fsa}. This relationship breaks down, however, if the inflaton decay is non-instantaneous. In this case the temperature of the thermal bath can exceed $T_{\rm rh}$, reaching a temperature $T_{\rm Max}$, with the magnitude of the ratio $T_{\rm rh}/T_{\rm Max}$ depending on the details of the inflation model.  Because high dimension operators are strongly weighted toward the largest temperatures, for operators with mass dimension\footnote{This assumes matter domination prior to reheating and the critical boundary at which production is enhanced is altered if one deviates from this assumption \cite{Bernal:2019mhf}.} $4+n\geq8$ dark matter production can be substantially enhanced compared to the instantaneous decay approximation \cite{Bernal:2019mhf}.  While this enhancement was an interesting observation, the portal operators for which it was relevant are often ad hoc, relying on particular symmetries to realize the high mass dimension. Notably, among other motivations, the topological portal provides a compelling example for which this enhanced production effect is relevant.

This paper is structured as follows. In Section~\ref{sec:portal}
we outline the construction of the topological portal and discuss
the stability of the dark pions. Subsequently, in
Section~\ref{S3} we derive the dark matter relic
abundance due to IR and UV freeze-in via the dimension-seven operator.
We examine under what circumstances the initial abundance of dark pions
can be exponentially enhanced through subsequent scatterings, so-called
\emph{explosive freeze-in}. In Section~\ref{sec:dim9-production} we consider
the limit in which the $Z'$ can be integrated out, giving rise to a
portal operator of mass dimension nine, and discuss the implications
of non-instantaneous reheating. We give our concluding remarks
in Section~\ref{sec:conclusions}.


\section{Topological Freeze-in Portal}
\label{sec:portal}

We consider the dark-sector construction of
\cite{Davighi:2025awm}, in which gauging dark baryon number produces a topological interaction between a vector mediator
and three dark pions. That work investigated thermal freeze-out through the semi-annihilation process $\chi\chi\to\chi Z'$, providing a
realization of the mechanism introduced in
\cite{DEramo:2010keq}. Here we investigate production from an initially negligible dark-pion abundance through freeze-in
\cite{Hall:2009bx}, including UV production through
non-renormalizable interactions \cite{Elahi:2014fsa}. We first
specify the model and conventions shared by the subsequent calculations.

\subsection{Dark sector and pion stability}
\label{sec:dark-sector}

Following \cite{Davighi:2025awm}, we consider an $SU(N_{c,D})$ gauge theory with $N_{c,D}\geq3$ and $N_f\geq2$ light Dirac dark-quark flavours and a gauged dark baryon number. Below confinement, we assume the chiral symmetry
breaking pattern
\beq
    SU(N_f)_L\times SU(N_f)_R\longrightarrow SU(N_f)_V,
\eeq
which yields $N_f^2-1$ pseudo-Nambu-Goldstone bosons. These dark pions are described by
\beq
    U=\exp\left(\frac{2i\Pi}{f_\chi}\right),
    \qquad \Pi=\chi^a t^a,
    \qquad \operatorname{Tr}(t^at^b)=\frac{\delta^{ab}}{2},
\eeq
where $f_\chi$ is the dark-pion decay constant. We denote the number of dark colours by $N_{c,D}$ to distinguish it from the QCD colour
factor $N_c=3$ entering the partonic cross sections.

 In what follows we specialise to $N_f=2$, for which the conventional
five-pion Wess-Zumino-Witten interaction is absent, whilst the
topological interaction associated with gauging dark baryon number
remains non-vanishing \cite{Davighi:2025awm}.
 Assuming equal dark-quark masses, the three dark pions form
a degenerate triplet under the unbroken $SU(2)_V$ flavour symmetry, with mass $m_\chi$. Since the Standard Model
particles and the mediator $Z'$ are dark-flavour singlets, flavour conservation forbids a single pion from decaying entirely into these states.

Pion stability is distinct from conservation of topological dark baryon number. The pion states carry no baryon number, whereas nontrivial field configurations can carry a winding charge.
The portal below is a flavour singlet and preserves the symmetry
protecting the pions \cite{Davighi:2025awm}.
Throughout, $n_\chi$ denotes the total pion density,
\beq
    n_\chi\equiv\sum_{a=1}^{N_f^2-1}n_{\chi^a},
\eeq
and we assume a flavour-symmetric population.

\subsection{The topological interaction}

Following \cite{Davighi:2025awm}, we introduce the
topological portal by gauging dark baryon number. The
associated vector boson $Z'$ couples to the dark baryon
current through
\beq
    \mathcal{L}\supset e_B Z'_\mu j_B^\mu,
\eeq
where $e_B$ is the gauge coupling. Below confinement, the
dark baryon current is represented in the pion effective
theory by the Skyrme current
\cite{Skyrme:1961vq,Goldstone:1981kk,Witten:1983tx},
\beq
    j_B^\mu
    =
    \frac{1}{24\pi^2}
    \epsilon^{\mu\nu\rho\sigma}
    \operatorname{Tr}\left[
        (U^\dagger\partial_\nu U)
        (U^\dagger\partial_\rho U)
        (U^\dagger\partial_\sigma U)
    \right].
\eeq
This current is identically conserved for smooth field
configurations. With the usual finite-energy boundary
conditions, the charge $\int d^3x\,j_B^0$ measures the
winding number of the pion field and is identified with
dark baryon number.

Expanding $U$ to the leading nonvanishing order in the pion
fields gives the interaction
\beq
    \mathcal{L}_{Z'3\chi}
    =
    \frac{e_B}{12\pi^2 f_\chi^3}
    f^{abc}\epsilon^{\mu\nu\rho\sigma}Z'_\mu
    \partial_\nu\chi^a
    \partial_\rho\chi^b
    \partial_\sigma\chi^c,
    \label{eq:top-int}
\eeq
where $[t^a,t^b]=if^{abc}t^c$. For the two-flavour theory
considered here, $f^{abc}=\epsilon^{abc}$.
The coefficient in Eq.~(\ref{eq:top-int})
fixes the schematic coupling introduced in
Eq.~(\ref{eq:dim7}) as $g_X=e_B/(12\pi^2)$.

For the scattering and decay calculations, we define
\beq
    C_\chi\equiv\frac{e_B}{2\pi^2 f_\chi^3}.
    \label{eq:Cchi}
\eeq
The factor of $3!$ relative to the coefficient in
Eq.~(\ref{eq:top-int}) arises from the
permutations of the three pion fields when deriving the
vertex. Taking all pion momenta to be incoming, the
vertex is
\beq
    V^\mu_{abc}
    =
    C_\chi f^{abc}
    \epsilon^{\mu\nu\rho\sigma}
    p_{1\nu}p_{2\rho}p_{3\sigma}.
\eeq
The antisymmetric momentum structure implies
$    (p_1+p_2+p_3)_\mu V^\mu_{abc}=0$,
so the longitudinal part of an internal $Z'$ propagator does not contribute. The resulting cross sections and decay width are derived in
Appendix~\ref{ApA}.

The interaction in Eq.~(\ref{eq:top-int})
has mass dimension seven and contains three derivatives
acting on the pion fields. This momentum dependence enhances
scattering at high energies, making the portal a natural
setting for UV freeze-in \cite{Elahi:2014fsa}.
The same interaction also allows the decay $Z'\to3\chi$
when $m_{Z'}>3m_\chi$, providing an additional production
channel if the mediator is populated in the thermal bath.
Thus, a single portal can support both UV-dominated
scattering production and infrared-dominated decay production.
Which contribution controls the relic abundance depends on
the particle masses, the mediator abundance, and the reheating
temperature.

\subsection{Connection to the Standard Model}
\label{subsec:mix}
\vspace{-2mm}

The connection to the Standard Model is provided by kinetic
mixing between the dark vector $Z'$ and the hypercharge
gauge boson \cite{Holdom:1985ag}. Following the convention
of \cite{Davighi:2025awm}, we write
\beq
    \mathcal{L}\supset
    -\frac14 B_{\mu\nu}B^{\mu\nu}
    -\frac14 Z'_{\mu\nu}Z'^{\mu\nu}
    -\frac{\epsilon}{2\cos\theta_W}
        Z'_{\mu\nu}B^{\mu\nu}
    +\frac12 m_{Z'}^2 Z'_\mu Z'^\mu,
    \label{eq:mix2}
\eeq
where $B_{\mu\nu}$ is the hypercharge field strength,
$Z'_{\mu\nu}=\partial_\mu Z'_\nu-\partial_\nu Z'_\mu$,
and $\theta_W$ is the weak mixing angle. 
In terms of the hypercharge mixing
parameter $\epsilon_Y$, defined as the coefficient of
$-Z'_{\mu\nu}B^{\mu\nu}/2$, this convention gives
$    \epsilon=\epsilon_Y\cos\theta_W$.

After diagonalizing the neutral gauge-boson kinetic and
mass terms, $Z'$ acquires couplings to Standard Model
currents. In the low-energy regime where the weak neutral
current contribution can be neglected, its coupling to
the electromagnetic current takes the approximate form
\beq
    \mathcal{L}\supset
    \epsilon e Z'_\mu J_{\rm EM}^\mu.
\eeq
For a quark with electric charge $Q_q$, this gives
\beq
    \mathcal{L}\supset
    \epsilon eQ_q Z'_\mu\bar q\gamma^\mu q.
    \label{eq:zp-coupling}
\eeq
Above the electroweak transition, the interaction is
instead described in terms of the hypercharge current,
with coupling proportional to $\epsilon_Y g_Y$.
For simplicity, we use the electromagnetic coupling in Eq.~\eqref{eq:zp-coupling}, above the electroweak transition this gives only an approximate
normalisation for the scattering rates.

Together with the topological interaction in
Eq.~(\ref{eq:top-int}), the quark coupling
allows dark-pion production through
\beq
    q\bar q\to Z'^*\to\chi\chi\chi.
\eeq
If the mediator is populated in the thermal bath and
$m_{Z'}>3m_\chi$, its decay provides another source of
dark pions. Once a pion population has been established,
the same topological vertex also permits
\beq
    Z'\chi\to\chi\chi,
\eeq
which is the inverse of the semi-annihilation process
studied in \cite{Davighi:2025awm}. Each reaction
produces one additional dark pion, allowing an initial
seed abundance to undergo exponential growth
\cite{Bringmann:2021tjr,Hryczuk:2021qtz}.
The relative importance of these channels is examined
in the following sections.

When the mediator mass is much larger than the energies
relevant to production, the $Z'$ can be integrated out.
Its exchange then generates a contact interaction between
a Standard Model current and three differentiated pion
fields. The resulting operator has mass dimension nine,
with its coefficient suppressed by an additional factor
of $m_{Z'}^{-2}$. The matching and production rates in
this limit are discussed in Section~\ref{sec:dim9-production}.
Thus, the dimension-seven and dimension-nine descriptions
apply to different mediator hierarchies within the same
underlying model.
Importantly, both descriptions must be used within the validity range
of the pion effective theory. We take its characteristic
cutoff to be $\Lambda_\chi\sim4\pi f_\chi$, following
\cite{Davighi:2025awm}, although lighter dark
resonances can restrict this range further. In particular, the
energies relevant to production must remain below
$\Lambda_\chi$.

\section{Topological Freeze-in via the Dimension-Seven Operator}
\label{S3}

\begin{figure}[!tb]
\centering
\begin{tikzpicture}
\begin{feynman}
  \vertex (d) at (0.5,0) {\(Z'\)};
  \vertex (e) at (2,0);
  \vertex (f) at (3,1) {\(\chi\)};
  \vertex (g) at (3,0) {\(\chi\)};
  \vertex (h) at (3,-1) {\(\chi\)};

  \diagram* {
    (d) -- [photon] (e),
    (f) -- [scalar] (e) -- [scalar] (g),
    (e) -- [scalar] (h)
  };
\end{feynman}
\end{tikzpicture}
\hspace{1 cm}
\begin{tikzpicture}
\begin{feynman}
  \vertex (a) at (-1,1) {\(q\)};
  \vertex (b) at (0,0);
  \vertex (c) at (-1,-1) {\(\bar{q}\)};
  \vertex (d) at (1, 0) {\(\otimes\)};
  \vertex (e) at (2,0);
  \vertex (f) at (3,1) {\(\chi\)};
  \vertex (g) at (3,0) {\(\chi\)};
  \vertex (h) at (3,-1) {\(\chi\)};
  \vertex (i) at (0.5,0.3) {\(B\)};
  \vertex (j) at (1.5, 0.3) {\(Z'\)};

  \diagram* {
    (a) -- [fermion] (b) -- [fermion] (c),
    (b) -- [photon] (e),
    (f) -- [scalar] (e) -- [scalar] (g),
    (e) -- [scalar] (h)
  };
\end{feynman}
\end{tikzpicture}
\hspace{1 cm}
\begin{tikzpicture}
\begin{feynman}
  \vertex (a) at (-1,1) {\(Z'\)};
  \vertex (b) at (0,0);
  \vertex (c) at (-1,-1) {\(\chi\)};
  \vertex (f) at (1,1) {\(\chi\)};
  \vertex (h) at (1,-1) {\(\chi\)};

  \diagram* {
    (a) -- [photon] (b) -- [scalar] (c),
    (b) -- [scalar] (f),
    (b) -- [scalar] (h)
  };
\end{feynman}
\end{tikzpicture}
\caption{Relevant processes for dark matter production via the dimension-seven
operator. From left to right, $Z'\to3\chi$, $q\bar q\to Z'^{(*)}\to3\chi$
and $\chi Z'\to\chi\chi$.}
\label{fig:dim7}
\end{figure}
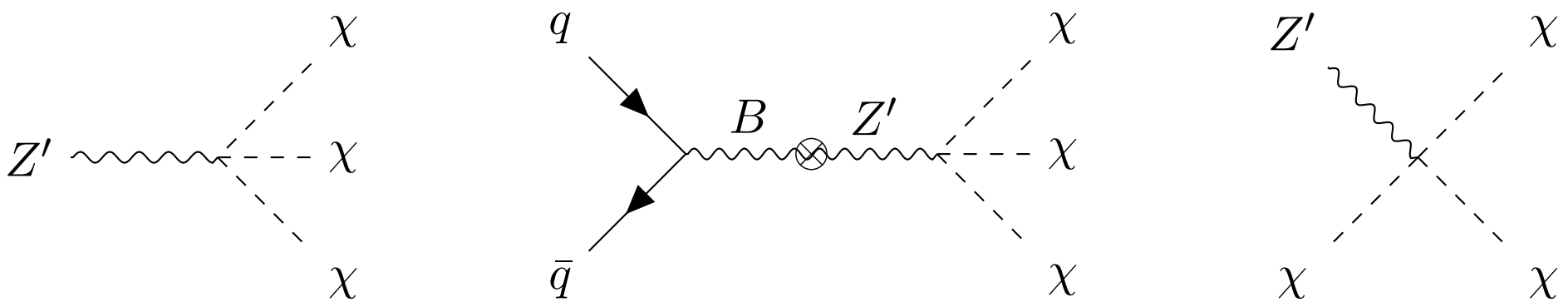

We start by considering the case in which the $Z'$ mediator is
sufficiently light that it must be retained as a dynamical degree of
freedom. Depending on the mass hierarchy
between the dark pions and the $Z'$ mediator, the dark matter relic
abundance can be established via either IR freeze-in from mediator
decays or UV freeze-in from scatterings of Standard Model states.
Moreover, in the presence of a thermal population of $Z'$ bosons,
the same topological interaction can lead to an exponential enhancement
of the initial dark pion abundance via explosive freeze-in. The
relevant processes are shown in Figure~\ref{fig:dim7}.

\subsection{IR Freeze-in from Mediator Decays}
\label{sec:subsec3-1}

Let us first consider the regime $3m_\chi<m_{Z'}<T_{\rm rh}$, in
which the mediator $Z'$ can go on shell and decay into three dark
pions. A vacuum estimate for thermalisation by scattering is
\cite{Davighi:2025awm}
\beq
    \epsilon \gtrsim \frac{1}{\alpha_{\rm em}}
    \left(\frac{T}{\sqrt{8\pi}\,M_{\rm Pl}}\right)^{1/2}
    \simeq 4\times 10^{-8}\left(\frac{T}{\rm GeV}\right)^{1/2}.
\eeq
This estimate alone does not establish a thermal population at
$T\gg m_{Z'}$. Plasma effects can suppress mixing for on-shell light
vectors (see e.g.~\cite{Hambye:2019dwd}). For a thermal population of
$Z'$, dark pion production can occur directly through the decay
$Z'\to3\chi$ (the first diagram in Figure~\ref{fig:dim7}). For
$m_\chi\ll m_{Z'}$ the decay rate is
\beq
    \Gamma_{Z' \rightarrow 3 \chi} \simeq \frac{N_f(N_f^2-1)}{8847360\pi^7}
      \frac{e_B^2 m_{Z'}^7}{f_\chi^6}~.
\label{eq:Zdecay}
\eeq

On the other hand, if $Z'$ is not initially present in the thermal bath,
one can still have the production of dark pions from $q\bar q\to3\chi$
(the second diagram in Figure~\ref{fig:dim7}) via a $Z'$ resonance.
In the narrow-width approximation the resonant scattering rate can
be directly related to the equilibrium decay rate, as we show below.
If $Z'$ is in thermal equilibrium, its decay reaction density is
\beq
\gamma_D(T)
&=
n_{Z'}^{\rm eq} \Gamma_{Z' \rightarrow 3 \chi} \left \langle \frac{m_{Z'}}{E_{Z'}} \right \rangle
\\
&=
\frac{g_{Z'} m_{Z'}^2T}{2\pi^2}
K_1(m_{Z'}/T)\,\Gamma_{Z' \rightarrow 3\chi}~,
\eeq
where the angular brackets denote the thermal average.
The process $q\bar q\to Z'\to3\chi$ contains the same
on-shell intermediate state. In the narrow-width limit,
$\Gamma_{\rm tot}\ll m_{Z'}$, the squared propagator becomes
\beq
\frac{1}{(s-m_{Z'}^2)^2+m_{Z'}^2\Gamma_{\rm tot}^2}
\;\longrightarrow\;
\frac{\pi}{m_{Z'}\Gamma_{\rm tot}}\,
\delta(s-m_{Z'}^2).
\eeq
Consequently, the resonant reaction density factorizes into
the inverse-decay reaction density and the probability
that the produced mediator decays into three dark pions
\beq
\gamma_{q\bar q\to3\chi}^{\rm res}
=
\gamma_{q\bar q\to Z'}\,
\frac{\Gamma_{Z' \rightarrow 3\chi}}{\Gamma_{\rm tot}}.
\eeq
Since the quarks are thermal, detailed balance gives
\beq
\gamma_{q\bar q\to Z'}
=
\gamma_{Z'\to q\bar q}^{\rm eq}
=
n_{Z'}^{\rm eq}
\frac{K_1(m_{Z'}/T)}{K_2(m_{Z'}/T)}\,\Gamma_{Z' \rightarrow q\bar{q}}.
\eeq
Combining these expressions yields
\beq
\gamma_{q\bar q\to3\chi}^{\rm res}
=
\gamma_D\,
\frac{\Gamma_{Z' \rightarrow q \bar{q}}}{\Gamma_{\rm tot}}
=
\gamma_D\,{\rm Br}(Z'\to q\bar q).
\label{eq:ghj}
\eeq
Since the decay of $Z'$ in the dark channel is strongly suppressed
by a factor of $(m_{Z'}/f_\chi)^6$ (cf.~Eq.~\eqref{eq:Zdecay}), it is
reasonable to consider the case in which the $Z'$ decays almost
entirely to SM particles. For a single quark flavour, neglecting the
quark mass, we have
\beq
\Gamma_{Z' \rightarrow q \bar{q}} \simeq
\frac{N_c^{\rm SM} \epsilon^2 e^2 Q_q^2}{12 \pi} m_{Z'}~.
\eeq
Summing Eq.~\eqref{eq:ghj} over all bath
channels replaces $\mathrm{Br}(Z'\to q\bar q)$ by
$\Gamma_{\rm bath}/\Gamma_{\rm tot}$. Thus, when the bath channels
dominate the mediator width, resonant scattering and equilibrium
decays provide equivalent descriptions of the on-shell contribution,
which should be counted only once. If the lifetime of the mediator
is comparable to or longer than the Hubble time, one must also
account for the time delay between the production and decay of the
mediator when determining the evolution of the dark pion abundance.

The Boltzmann equation governing the evolution of the dark matter
density due to decays can be written as
\beq
    \frac{dn_{\chi}}{dt} + 3 H n_{\chi} = 3 n_{Z'} \Gamma_{Z' \rightarrow 3 \chi} \left \langle \frac{m_{Z'}}{E_{Z'}} \right \rangle.
\eeq
For $n_{Z'}=n_{Z'}^{\rm eq}$ and $m_\chi\ll m_{Z'}\ll T_{\rm rh}$
the decay yield is
\beq
    Y_{Z'\rightarrow3 \chi} \simeq \frac{27\sqrt{10}\,N_f(N_f^2-1)}
         {524288\pi^{11}g_{*}\sqrt{g_{*}}}
    \frac{e_B^2 M_{\rm Pl}m_{Z'}^5}{f_\chi^6},
\label{eq:dim7-decay}
\eeq
and the relic density is
\beq
     \Omega_{Z' \rightarrow 3 \chi} h^2 \simeq 0.1 \times
    \left( \frac{e_B}{0.1} \right)^2~\left( \frac{m_{\chi}}{ \text{GeV}} \right)~\left( \frac{m_{Z'}}{\text{TeV}} \right)^5~\left( \frac{80 \text{ TeV}}{f_{\chi}} \right)^6~.
\eeq
The decay contribution is infrared dominated, with most production
at $T$ of order $m_{Z'}$ or somewhat below. The decay width and yield
are derived in Appendix~\ref{app:zprime-decay}. We return to the
effect of subsequent $\chi Z'\to\chi\chi$ scatterings on this
abundance in Section~\ref{sec:explosive-freezein}.

\subsection{UV Freeze-in from Scatterings}
\label{sec:uv-seven}
In the regime $m_{Z'} \ll m_{\chi}, T_{\rm rh}$, freeze-in production of the dark pions proceeds through the $s$-channel scattering $q \bar{q} \rightarrow 3 \chi$ (the second diagram in Figure~\ref{fig:dim7}).
Production is UV dominated,
with the dominant contribution arising at
$T_{\rm FI}\simeq T_{\rm rh}$. For $m_\chi\ll T_{\rm rh}$, summing the yield in
Eq.~\eqref{eq:appendix-UV7-yield} over the incoming quark
flavors (with $d_q=d_{\bar q}=2N_c^{\rm SM}$) gives
\beq
Y_{q\bar q\rightarrow3\chi}\simeq
\frac{27\sqrt{10}}{5120\pi^{14}}\,
\frac{\epsilon^2e^2e_B^2N_f(N_f^2-1)}
{N_c^{\rm SM}g_{*}\sqrt{g_{*}}}
\left(\sum_q d_qd_{\bar q}Q_q^2\right)
\frac{M_{\rm Pl}T_{\rm rh}^5}{f_\chi^6},
\label{eq:yield-UV7i}
\eeq
The corresponding relic density is
\beq
\Omega_{q\bar q\rightarrow3\chi}h^2
\simeq
0.1 \times
\left(\frac{e_B}{0.1}\right)^2
\left(\frac{\epsilon}{10^{-3}}\right)^2
\left(\frac{m_\chi}{100\,\mathrm{GeV}}\right)
\left(\frac{T_{\rm rh}}{10\,\mathrm{TeV}}\right)^5
\left(\frac{150\,\mathrm{TeV}}{f_\chi}\right)^6.
\eeq

For $m_\chi\gg T_{\rm rh}$, the production of dark pions is Boltzmann suppressed, as the energy scale at which dark matter production occurs is much higher than $T_{\rm rh}$, the average energy available in the thermal bath \cite{Cosme:2023xpa, Giudice:2000ex, Bernal:2025fcl, Bernal:2026clv} at reheating. The threshold expansion derived in Appendix~\ref{app:qqbar-3chi} gives
$\sigma_{q\bar q\rightarrow3\chi}\propto
(\sqrt{s}-3m_\chi)^4$.
Using the corresponding yield in
Eq.~\eqref{eq:thrY7}, and again summing over
incoming quark flavors, we obtain
\beq
Y_{q\bar q\rightarrow3\chi}\simeq
\frac{135\sqrt{15}}{8192\pi^{25/2}}\,
\frac{\epsilon^2e^2e_B^2N_f(N_f^2-1)}
{N_c^{\rm SM}g_{*}\sqrt{g_{*}}}
\left(\sum_q d_qd_{\bar q}Q_q^2\right)
\frac{ M_{\rm Pl}m_\chi^5}{f_\chi^6}
\Gamma\!\left(-\frac32,\frac{3m_\chi}{T_{\rm rh}}\right),
\label{eq:yield-BSUV7}
\eeq
where $\Gamma(a,z)$ is the upper incomplete gamma
function. This expression integrates the leading
threshold reaction density.
For $m_\chi/T_{\rm rh}\gg1$, Eq.~\eqref{eq:yield-BSUV7}
reduces to  (see Appendix~\ref{app:reaction-density})
\beq
Y_{q\bar q\rightarrow3\chi}\simeq
\frac{15\sqrt{5}}{8192\pi^{25/2}}\,
\frac{\epsilon^2e^2e_B^2N_f(N_f^2-1)}
{N_c^{\rm SM}g_{*}\sqrt{g_{*}}}
\left(\sum_q d_qd_{\bar q}Q_q^2\right)
\frac{ M_{\rm Pl}m_\chi^5}{f_\chi^6}
\left(\frac{T_{\rm rh}}{m_\chi}\right)^{5/2}
e^{-3m_\chi/T_{\rm rh}}.
\eeq

\begin{figure}[!tb]
    \centering
    \includegraphics[width=0.493\linewidth]{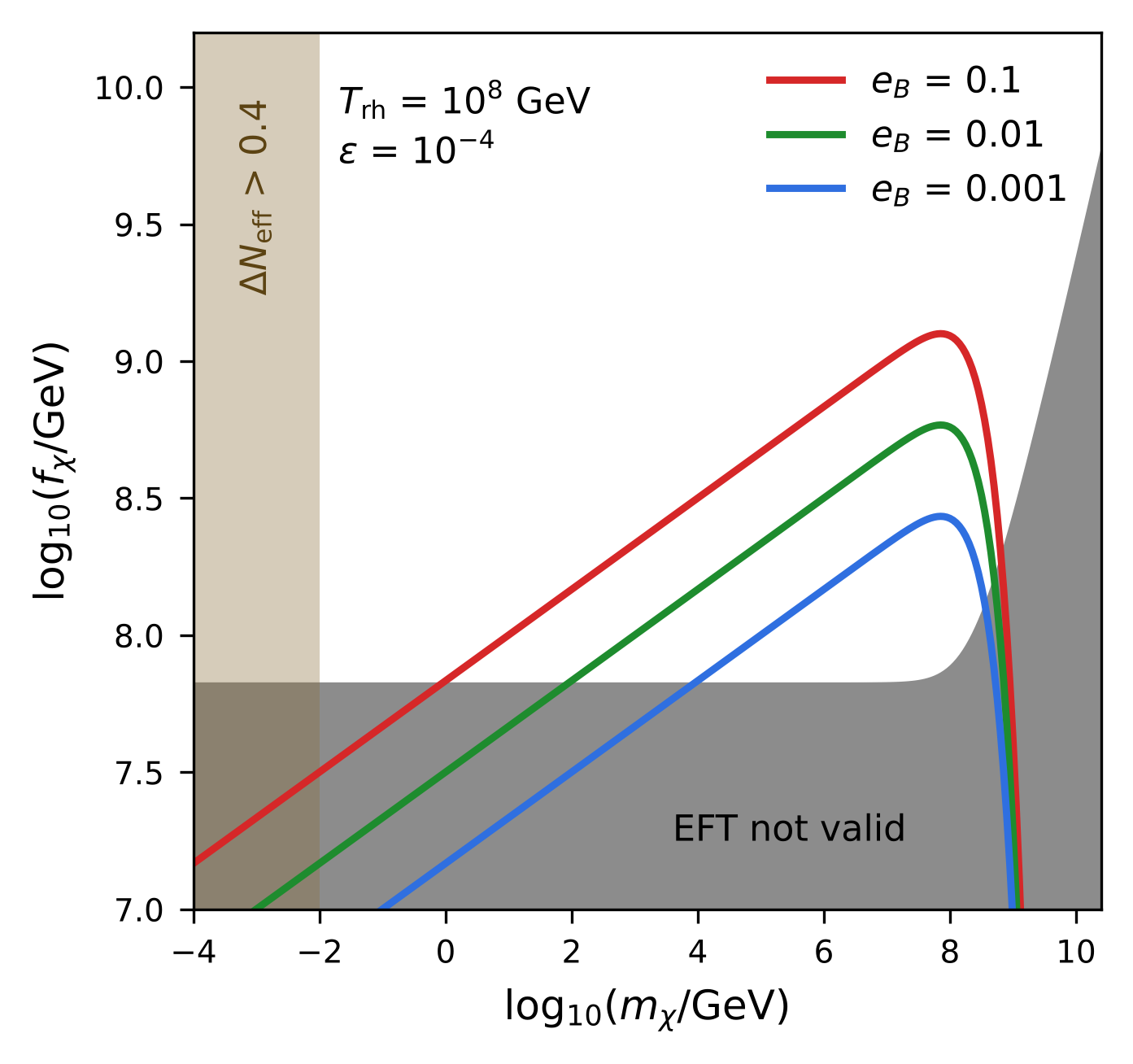}\hfill
    \includegraphics[width=0.493\linewidth]{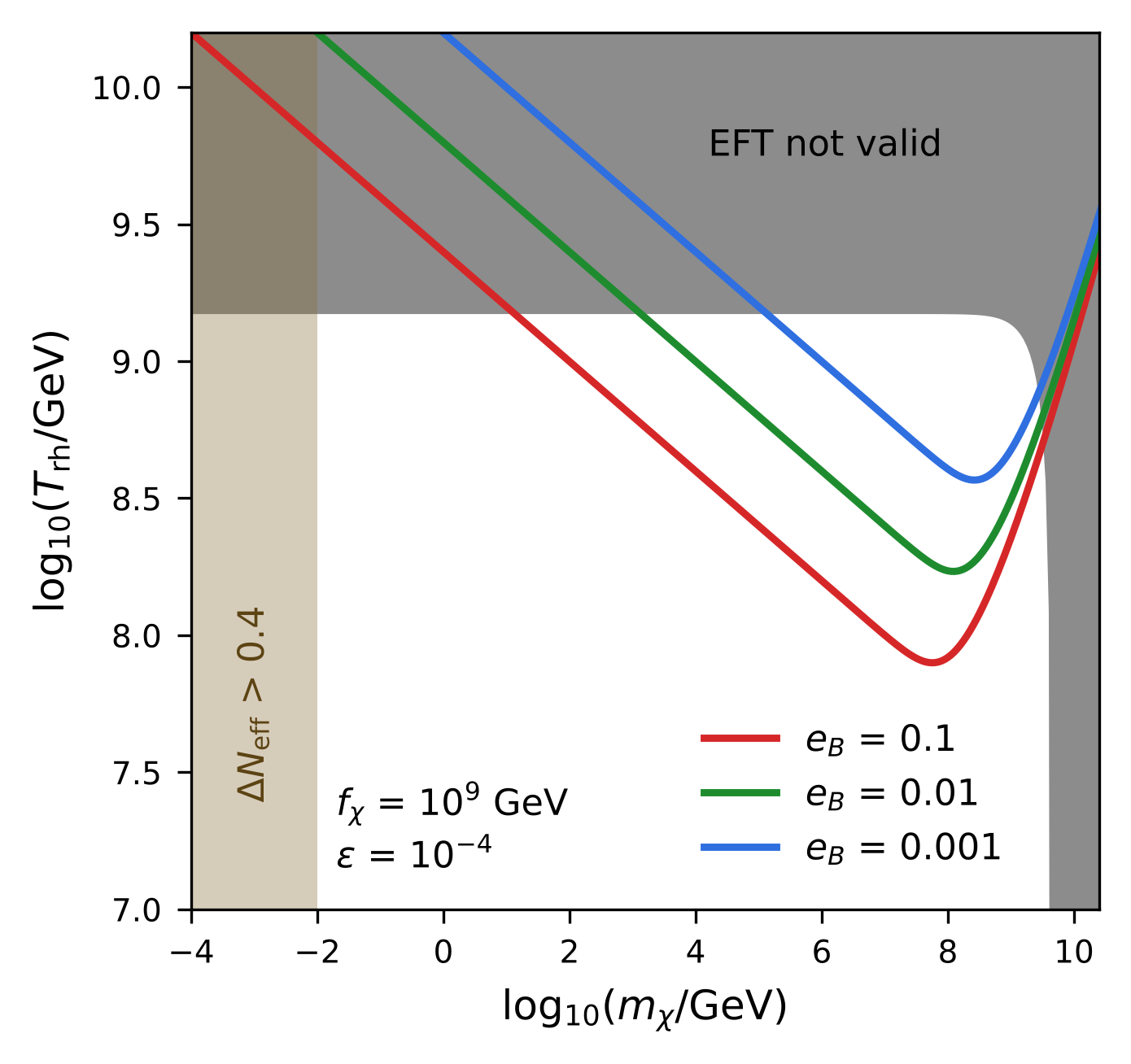}
\vspace{-3mm}    \caption{\textbf{Freeze-in via the dimension-seven operator with a UV seed.}
    Contours of $\Omega_\chi h^2\simeq0.12$ from $q\bar q\to3\chi$ for
    $m_{Z'}\ll m_\chi,T_{\rm rh}$ and $\epsilon=10^{-4}$ with $N_f=2$,
    at $T_{\rm rh}=10^8~\mathrm{GeV}$ (left) and
    $f_\chi=10^9~\mathrm{GeV}$ (right). We assume a negligible
    $Z'$ population during production. In the grey regions the
    mean collision energy exceeds $4\pi f_\chi$. The brown band
    indicates the BBN bound.}
    \label{fig:dim7UV}
\end{figure}

Figure~\ref{fig:dim7UV} considers the light-mediator scattering regime,
with $\epsilon=10^{-4}$ and $e_B=0.1$, $0.01$, and $0.001$ shown in
red, green, and blue. The left panel fixes $T_{\rm rh}=10^8~\mathrm{GeV}$
and varies $f_\chi$, while the right panel fixes $f_\chi=10^9~\mathrm{GeV}$
and varies $T_{\rm rh}$. For $m_{Z'}\ll T_{\rm rh}$, the plasma
effects discussed in Section~\ref{sec:subsec3-1} suppress the
production of on-shell $Z'$ bosons via kinetic mixing; we assume that
reheating does not populate the $Z'$ directly and that its abundance
is negligible during UV freeze-in. In this case $\chi Z'\to\chi\chi$
is inactive and we consider the contribution from $q\bar q\to3\chi$
alone.

For $m_\chi\ll T_{\rm rh}$, Eq.~\eqref{eq:yield-UV7i} gives
$f_\chi\propto m_\chi^{1/6}$ at fixed $T_{\rm rh}$ and
$T_{\rm rh}\propto m_\chi^{-1/5}$ at fixed $f_\chi$, along the
respective relic-density contours. When $m_\chi$ becomes larger than $T_{\rm rh}$, production enters the
Boltzmann-suppressed regime. The seed reaction requires a total
incoming energy of at least $3m_\chi$, giving the Boltzmann-suppression
factor $e^{-3m_\chi/T}$. The decreasing production efficiency explains
the sharp downward turn of $f_\chi$ in the left panel of Figure~\ref{fig:dim7UV} and the upward
turn of $T_{\rm rh}$ in the right panel. Accordingly, a stronger interaction or a
higher $T_{\rm rh}$ is needed to recover the observed abundance.

\begin{figure}[!tb]
    \centering
    \includegraphics[width=0.515\linewidth]{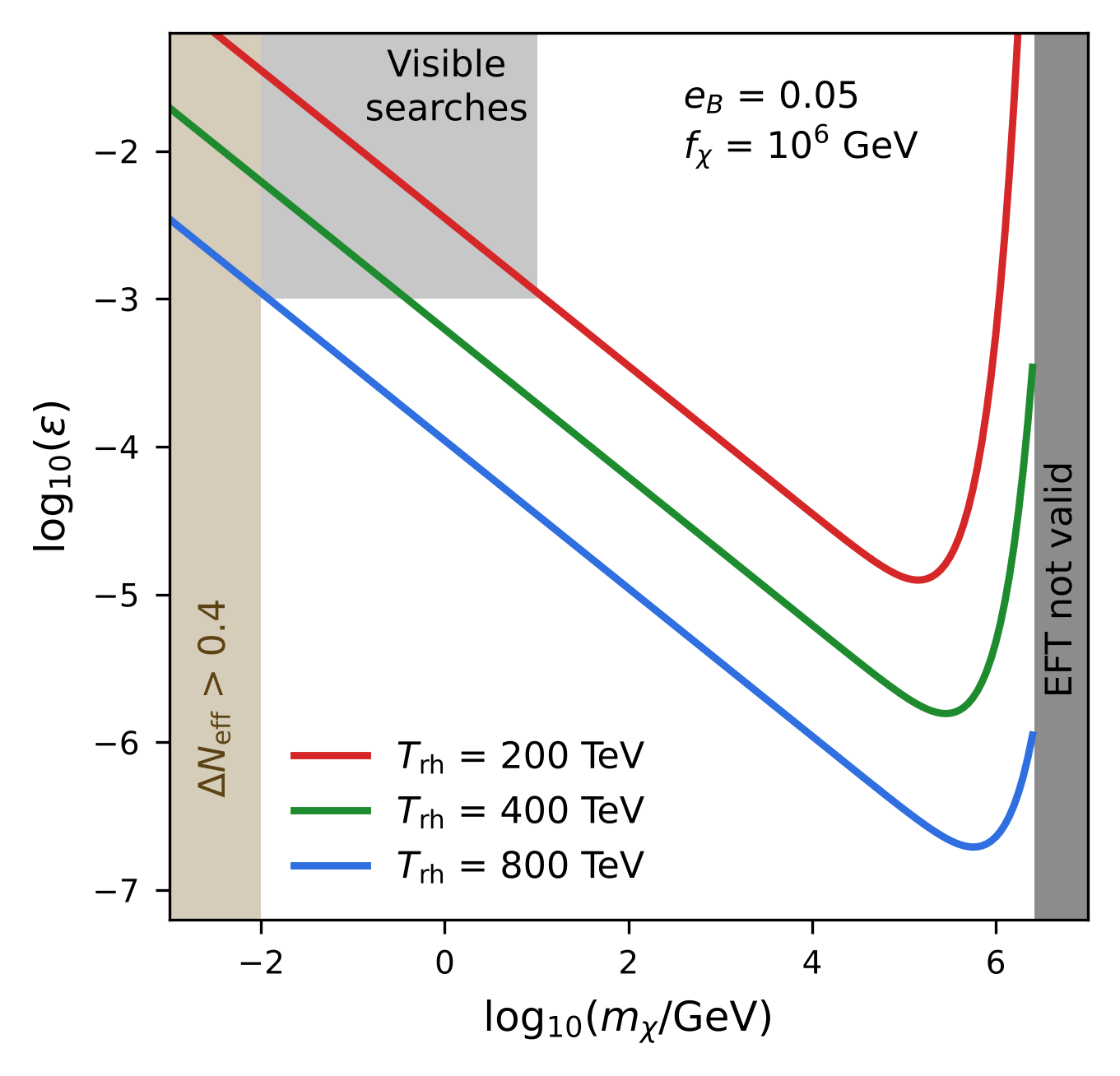}
    \caption{Contours of $\Omega_\chi h^2\simeq0.12$ from
    $q\bar q\to3\chi$ in the $(m_\chi,\epsilon)$ plane, for $N_f=2$, with 
    $e_B=0.05$ and $f_\chi=10^6~\mathrm{GeV}$. The light-grey
    region illustrates the reach of visible dark-photon searches
    for $10~\mathrm{MeV}<m_{Z'}<m_\chi$
    \cite{BaBar:2014zli,NA482:2015wmo}. The dark-grey region
    violates the EFT condition and the brown band indicates the
    adopted BBN cut.}
    \label{fig:dim7eps}
\end{figure}

Figure~\ref{fig:dim7eps} displays the relic density contours in the
$(m_\chi,\epsilon)$ plane for $e_B=0.05$ and $f_\chi=10^6~\mathrm{GeV}$.
The red, green, and blue curves correspond to $T_{\rm rh}=200$, $400$,
and $800~\mathrm{TeV}$, respectively. We also show the limits from
BaBar~\cite{BaBar:2014zli} and NA48/2~\cite{NA482:2015wmo} for
$10~\mathrm{MeV}<m_{Z'}<m_\chi$. In Figures~\ref{fig:dim7UV}
and~\ref{fig:dim7eps} we follow \cite{Davighi:2025awm} in
adopting a lower limit of $10~\mathrm{MeV}$ on $m_\chi$.
A light $Z'$ in equilibrium at the time of BBN can violate the
bound $\Delta N_{\rm eff}\lesssim0.4$ even if its abundance was
negligible at reheating.

\subsection{Explosive Freeze-in}
\label{sec:explosive-freezein}

In addition to producing dark pions directly from the Standard Model bath,
the topological interaction permits processes in which an existing dark
pion initiates the production of another pion. We now consider the case in which
a thermal population of $Z'$ bosons is present at reheating. A
relativistic distribution initially at the bath temperature retains
this form under free redshifting for constant entropy degrees of
freedom. For a light mediator
($m_{Z'}<T_{\rm rh}$), the relevant process is $\chi Z'\to\chi\chi$
(the rightmost diagram in Figure~\ref{fig:dim7}).\footnote{Analogously
to the decay-resonance correspondence discussed in
Section~\ref{sec:subsec3-1}, summing the resonant contributions to
$q\bar q\chi\to\chi\chi$ and the analogous processes over all bath
channels reproduces the $\chi Z'\to\chi\chi$ rate evaluated with an
equilibrium mediator distribution in the stationary, narrow-width
approximation, provided that decays to bath particles dominate the
mediator width.}
Each forward reaction increases the total pion number by one. Its
contribution is therefore linear in the existing pion density and can
amplify the seed population through exponential growth
\cite{Bringmann:2021tjr, Hryczuk:2021qtz,Bhatia:2023yux, Bhatia:2026kvp}.

In order to calculate the thermally averaged rates for explosive
freeze-in, one must specify the momentum distribution of the existing
dark pions. As shown in Appendix~\ref{sec:explosive-distribution}, for
relativistic dark pions produced via $q\bar q\to3\chi$ the mean energy
per injected pion is $10T/3$ for the dimension-seven operator.
For simplicity we approximate the relativistic pion distribution by a
Maxwell-Boltzmann distribution at the bath temperature, with its
normalization determined by the pion abundance. For decay seeds the
momentum distribution can differ appreciably from this form
\cite{Bhatia:2023yux}.

Using detailed balance and the flavor-averaged semi-annihilation
cross section of \cite{Davighi:2025awm}, we obtain the
transformation rate per existing pion (see Appendix~\ref{app:tr-seven})
\beq
\Gamma_{\rm tr}^{(7)}(T)\simeq
\frac{3N_fe_B^2}{8\pi^7f_\chi^6}T^7,
\qquad T\gg m_\chi,m_{Z'}.
\label{eq:e-rel}
\eeq

We first consider the case when
$m_\chi\gg m_{Z'}$ and, in contrast to the examples of
Section~\ref{sec:uv-seven}, assume a thermal population of $Z'$ bosons
at reheating. We isolate the contribution from the
$q\bar q\to3\chi$ seed.\footnote{If $Z'$ is present in the thermal
bath, dark pions can also be produced in pairs via $Z'Z'\to\chi\chi$
\cite{Davighi:2025awm}. For a fixed $Z'$ abundance this process is
independent of the kinetic mixing and can therefore provide the
dominant seed for small $\epsilon$.} Since each transformation produces one net additional pion, the linearized Boltzmann equation is
\beq
\dot n_\chi+3Hn_\chi=3\gamma_{\rm seed}+\Gamma_{\rm tr}n_\chi.
\eeq
Here $\gamma_{\rm seed}$ counts seed events $q \bar{q} \rightarrow 3 \chi$, each of which creates three
pions. Changing variables to $Y_\chi=n_\chi/s_{\rm ent}$, where $s_{\rm ent}$ is the entropy density of the thermal bath, and $x=m_\chi/T$,
\beq
\frac{dY_\chi}{dx}=S_{\rm seed}(x)
+\frac{\Gamma_{\rm tr}(x)}{H(x)x}Y_\chi,
\eeq
with
\beq
 S_{\rm seed}(x)=\frac{3\gamma_{\rm seed}(x)}{s_{\rm ent}(x)H(x)x}.
\eeq
With $x_{\rm rh}=m_\chi/T_{\rm rh}$ and $Y_\chi(x_{\rm rh})=0$,
the integrating-factor solution is
\beq
Y_\chi(x)=\int_{x_{\rm rh}}^x dx'\,S_{\rm seed}(x')
\exp\!\left[\int_{x'}^x dx''\,
\frac{\Gamma_{\rm tr}(x'')}{H(x'')x''}\right].
\label{eq:exp-gen}
\eeq
Notably, particles produced earlier experience a larger integrated growth.

For relativistic dimension-seven scattering seeds,
$\gamma_{\rm seed}\propto T^{10}$ and
$\Gamma_{\rm tr}^{(7)}\propto T^7$. Consequently, both $S_{\rm seed}(x)$ and
$\Gamma_{\rm tr}(x)/[H(x)x]$ scale as $x^{-6}$. We define
\beq
\mathcal E_7= \int_{x_{\rm rh}}^\infty dx''\,
\frac{\Gamma^{(7)}_{\rm tr}(x'')}{H(x'')x''}=
\frac{9\sqrt{10}N_fe_B^2 M_{\rm Pl}}
{40\pi^8\sqrt{g_{*}}f_\chi^6}
T_{\rm rh}^5.
\label{eq:exp7-rel}
\eeq
Significant amplification then requires
$\mathcal E_7\gtrsim1$, or parametrically
\beq
T_{\rm rh}\gtrsim
\left(\frac{40\pi^8\sqrt{g_{*}}f_\chi^6}
{9\sqrt{10}N_fe_B^2 M_{\rm Pl}}\right)^{1/5}.
\eeq
The strong dependence of $\mathcal E_7$ on $T_{\rm rh}$ follows
from the three derivatives in the topological interaction.

For $m_\chi\gg T_{\rm rh}$ the seed production is Boltzmann
suppressed. Moreover, for an incoming dark pion at rest and
$m_{Z'}^2\ll m_\chi T$, the process $\chi Z'\to\chi\chi$
requires a minimum bath energy of approximately $3m_\chi/2$. Thus, in this approximation,
$\Gamma_{\rm tr}^{(7),\rm cold}\propto e^{-3m_\chi/(2T)}$.
The corresponding growth exponent is given in
Eq.~\eqref{eq:exp7-cold} of Appendix~\ref{app:tr-seven}.

For $m_\chi\ll m_{Z'}\ll T_{\rm rh}$, the mediator in the thermal
bath gives seeds through $Z'\to3\chi$. Isolating this contribution
and setting $z=m_{Z'}/T$, $z_{\rm rh}=m_{Z'}/T_{\rm rh}$ and
$z_f=m_{Z'}/T_f$, where $T_f$ is the temperature at which we
evaluate the yield, Eq.~\eqref{eq:exp-gen} becomes
\beq
Y_\chi(T_f)={}&
\frac{135\sqrt{90}\,g_{Z'} M_{\rm Pl}\Gamma_{Z'\to3\chi}}
{4\pi^5g_{*}\sqrt{g_{*}}m_{Z'}^2}
\int_{z_{\rm rh}}^{z_f}dz\,z^3K_1(z)
\times\exp\!\left[
\int_z^{z_f}\frac{du}{u}
\frac{\Gamma_{\rm tr}^{(7)}(m_{Z'}/u)}{H(m_{Z'}/u)}\right].
\eeq

\begin{figure}[!tb]
    \centering
    \includegraphics[width=0.525\linewidth]{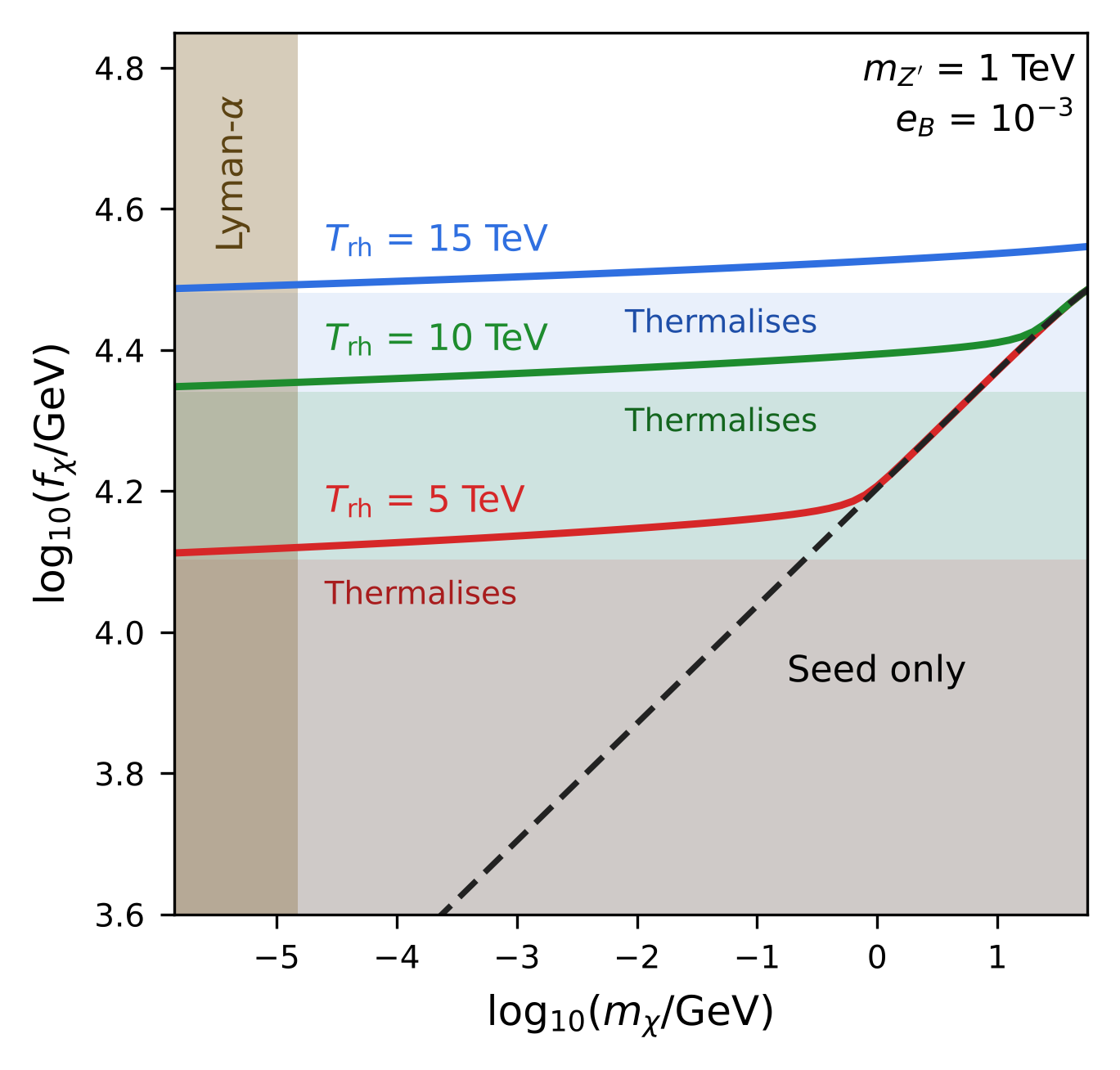}
\vspace{-4mm}    \caption{\textbf{Freeze-in via the dimension-seven operator with
    an IR seed.} Relic-density contours satisfying
    $\Omega_\chi h^2\simeq0.12$ in the $(m_\chi,f_\chi)$ plane for $N_f=2$ with 
    $m_{Z'}=1~\mathrm{TeV}$ and $e_B=10^{-3}$. The red, green, and
    blue solid curves include explosive amplification of the decay
    seed for $T_{\rm rh}=5$, $10$, and $15~\mathrm{TeV}$, respectively,
    while the black dashed curve shows the seed-only result. 
    The red, green and blue shaded regions indicate thermalisation
for $T_{\rm rh}=5$, $10$ and $15~\mathrm{TeV}$, respectively. The brown band indicates the Lyman-$\alpha$
    bound \cite{Decant:2021mhj}.}
    \label{fig:dim7IR}
    \vspace{-4mm} 
\end{figure}

Figure~\ref{fig:dim7IR} shows the relic-density contours in the $(m_\chi,f_\chi)$ plane
for $m_{Z'}=1~\mathrm{TeV}$ and $e_B=10^{-3}$, with
$T_{\rm rh}=5$, $10$, and $15~\mathrm{TeV}$ represented by the red,
green, and blue curves, respectively. In the displayed mass range,
$m_\chi \ll m_{Z'}<T_{\rm rh}$, so the on-shell $Z'\to3\chi$ is open
and provides the seed population in this example. The black dashed
curve shows the abundance from this source alone, given by
Eq.~\eqref{eq:dim7-decay} in the limit $m_{Z'}\ll T_{\rm rh}$. The amplified contours lie above the seed-only curve because amplification
allows the observed abundance to be obtained with a weaker interaction,
corresponding to a larger $f_\chi$. At low masses, the contours are nearly horizontal since production is dominated by amplification. In this regime, small changes in
$f_\chi$ strongly affect the integrated growth and can compensate
for large changes in the required yield. Increasing $T_{\rm rh}$ consequently raises the amplified contour even though the ordinary decay seed is approximately insensitive to reheating. 

Towards larger $m_\chi$, the amplified curves approach the seed-only contour
as the amplification required along the relic-density contour decreases.
The displayed pion masses remain well below both $m_{Z'}$ and
$T_{\rm rh}$. Thus the change in slope reflects a transition from
amplification-dominated to seed-dominated production. 
The red, green and blue shaded regions indicate where the dark
pions are expected to thermalise with the bath for $T_{\rm rh}=5$,
$10$ and $15~\mathrm{TeV}$, respectively. We estimate the onset
of thermalisation by requiring that the abundance obtained from
the linearised Boltzmann equation satisfies
$Y_\chi\geq Y_\chi^{\rm eq}$, at which point freeze-in
 breaks down \cite{Bernal:2025fcl}.

Notably, the large values of $f_\chi$ required by the dimension-7
freeze-in benchmarks also suppress elastic dark-pion
self-scattering. Away from resonances, the leading chiral
interaction gives
\beq
    \frac{\sigma_{\chi\chi\to\chi\chi}}{m_\chi}
    \propto \frac{m_\chi}{f_\chi^4}.
    \label{eq:self-scattering}
\eeq
Astrophysical
upper limits on the self-scattering cross section per unit
mass therefore translate into lower bounds on $f_\chi$ at
fixed $m_\chi$ \cite{Davighi:2025awm}. The values of $f_\chi$ along the relic-density
contours in Figures~\ref{fig:dim7UV}--\ref{fig:dim7IR} lie far
above these lower bounds, making the corresponding elastic
self-interactions too weak to appreciably modify galactic
halo dynamics. Thus, within the non-resonant chiral description,
self-interaction constraints do not further restrict the
displayed freeze-in parameter space.

\section{Topological Freeze-in via the Dimension-Nine Operator}
\label{sec:dim9-production}

We next consider the case in which the $Z'$ mediator is sufficiently
heavy that it can be integrated out. As we shall see, in this limit
the leading interaction connecting the dark pions to the Standard Model
is of mass dimension nine. This provides a particularly interesting
example of UV freeze-in, both because of the high mass dimension of
the portal operator and because of the resulting sensitivity of the
dark matter relic abundance to the early cosmological history.

\subsection{Integrating Out the Mediator}
\label{subsec:dim9}

The topological operator of Eq.~(\ref{eq:dim7}) couples the dark pions to the mediator, but not to the Standard Model. The connection to the visible sector is provided by kinetic mixing of $Z'_\mu$ with hypercharge \cite{Holdom:1985ag}, as given in Eq.~(\ref{eq:mix2}).
In this case dark matter production proceeds via $q\bar q\to\chi\chi\chi$ with the mediator exchanged in the $s$-channel. For $m_{Z'}\gg T_{\rm Max}$, however, provided that the contribution from resonant production is negligible and the relevant centre-of-mass energies are well below $m_{Z'}$, the mediator may itself be integrated out. We now identify the resulting operator, which requires a little care.

Importantly, kinetic mixing is a two-derivative operator, and so the two-point insertion in Eq.~(\ref{eq:mix2}) is momentum dependent
\beq
-\frac{\epsilon_Y}{2}Z'_{\mu\nu}B^{\mu\nu}
~\longrightarrow~
i\epsilon_Y\left(q^2g^{\mu\nu}-q^\mu q^\nu\right).
\eeq
 The second term does not contribute due to conservation of the Skyrme current.
Working in the electromagnetic coupling approximation introduced in Section~\ref{subsec:mix}, the coefficient of the resulting effective operator is parametrically
\beq
eQ_q
\underbrace{\frac{1}{q^2}}_{\gamma}
\cdot
\underbrace{\epsilon q^2}_{\rm mixing}
\cdot
\underbrace{\frac{1}{m_{Z'}^2}}_{Z'}
\cdot
\frac{g_X}{f_\chi^3}
=
\frac{\epsilon eQ_qg_X}{m_{Z'}^2f_\chi^3} ,
\eeq
where the factor of $q^2$ carried by the mixing insertion cancels the $1/q^2$ of the light propagator. It follows that the portal is the dimension-nine operator
\beq
\mathcal L\supset
\frac{Q_q}{12\pi^2\Lambda^5}
\left(\bar q\gamma_\mu q\right)
\epsilon^{\mu\nu\alpha\beta}f^{abc}
\partial_\nu\chi^a\partial_\alpha\chi^b\partial_\beta\chi^c ,
\label{eq:dim9}
\eeq
suppressed by the effective scale
\beq
\Lambda^5\equiv\frac{m_{Z'}^2f_\chi^3}{\epsilon e e_B} .
\label{eq:Lambda}
\eeq
Note that Eq.~(\ref{eq:dim9}) is not what one might naively expect upon diagonalizing the gauge kinetic terms. In particular, one might expect that the photon and $Z$ acquire couplings to the dark pions of order $\epsilon$, suggesting a dimension-seven process $Z\to\chi\chi\chi$ suppressed only by the mixing parameter and with no $1/m_{Z'}^2$ suppression. However, this expectation neglects the mass mixing induced by the field redefinition. Specifically, after diagonalizing both the kinetic and mass terms, the apparent coupling to the photon vanishes, whilst the coupling to the $Z$ is suppressed by $m_Z^2/m_{Z'}^2$ in the limit $m_{Z'}\gg m_Z$, consistent with the above operator counting.

\begin{figure}[!tb]
\centering
\begin{tikzpicture}
\begin{feynman}
  \vertex (a) at (-1,1) {\(q\)};
  \vertex (b) at (0,0);
  \vertex (c) at (-1,-1) {\(\bar{q}\)};
  \vertex (f) at (1,1) {\(\chi\)};
  \vertex (h) at (1,-1) {\(\chi\)};
  \vertex (g) at (1.2,0) {\(\chi\)};

  \diagram* {
    (a) -- [fermion] (b) -- [fermion] (c),
    (b) -- [scalar] (f),
    (b) -- [scalar] (h),
    (b) -- [scalar] (g)
  };
\end{feynman}
\end{tikzpicture}
\hspace{2 cm}
\begin{tikzpicture}
\begin{feynman}
  \vertex (a) at (-1,1) {\(q\)};
  \vertex (b) at (0,0);
  \vertex (c) at (-1,-1) {\(\chi\)};
  \vertex (f) at (1,1) {\(q\)};
  \vertex (h) at (1,-1) {\(\chi\)};
  \vertex (g) at (1.2,0) {\(\chi\)};

  \diagram* {
    (a) -- [fermion] (b) -- [fermion] (f),
    (c) -- [scalar] (b) -- [scalar] (g),
    (b) -- [scalar] (h)
  };
\end{feynman}
\end{tikzpicture}
\hspace{2 cm}
\begin{tikzpicture}
\begin{feynman}
  \vertex (a) at (-1,1) {\(q\)};
  \vertex (b) at (0,0);
  \vertex (c) at (-1,-1) {\(\chi\)};
  \vertex (f) at (-1.2,0) {\(\bar{q}\)};
  \vertex (h) at (1,-1) {\(\chi\)};
  \vertex (g) at (1,1) {\(\chi\)};

  \diagram* {
    (a) -- [fermion] (b) -- [fermion] (f),
    (c) -- [scalar] (b) -- [scalar] (g),
    (b) -- [scalar] (h)
  };
\end{feynman}
\end{tikzpicture}
\caption{Relevant processes for dark matter production via the dimension-nine
operator. From left to right, $q\bar q\to3\chi$, $q\chi\to q\chi\chi$ and
$q\bar q\chi\to\chi\chi$.}
\label{fig:dim9-diagrams}
\end{figure}
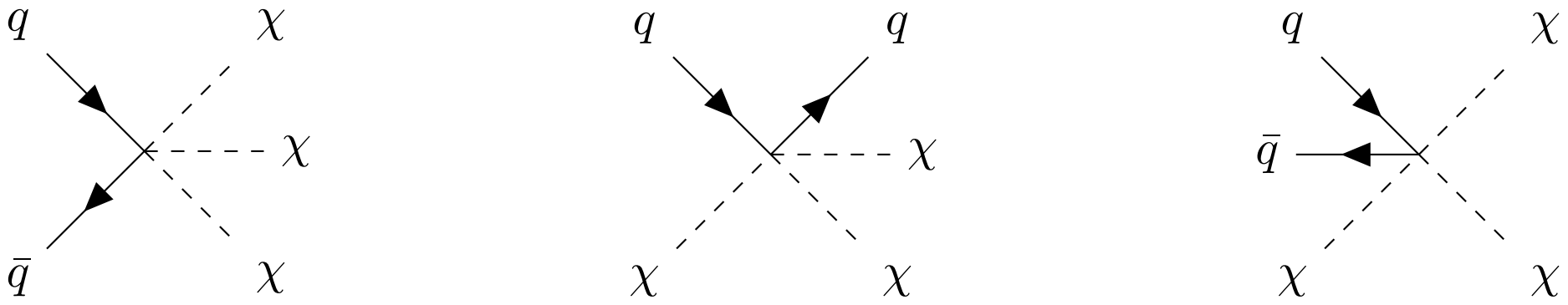

\subsection{UV Freeze-in from Scatterings}
\label{sec:uv-nine}

The first diagram in Figure~\ref{fig:dim9-diagrams} gives the
production of dark pions via $q\bar q\to3\chi$. For $m_\chi\ll T_{\rm rh}$,
it follows from Eq.~\eqref{eq:Lambda} (using Eq.~\eqref{eq:appendix-UV9-yield}
of Appendix~\ref{app:reaction-density} and summing over the
incoming quark flavors with $d_q=d_{\bar q}=2N_c^{\rm SM}$) that
\beq
Y_{q\bar q\rightarrow3\chi}\simeq
\frac{225\sqrt{10}}{8\pi^{14}}\,
\frac{N_f(N_f^2-1)}
{N_c^{\rm SM}g_{*}\sqrt{g_{*}}}
\left(\sum_q d_qd_{\bar q}Q_q^2\right)
\frac{M_{\rm Pl}T_{\rm rh}^9}{\Lambda^{10}}.
\label{eq:yield-UV9i}
\eeq
The corresponding relic density is
\beq
\Omega_{q\bar q\rightarrow3\chi}h^2
\simeq
0.1 \times
\left(\frac{m_\chi}{100\,\mathrm{GeV}}\right)
\left(\frac{T_{\rm rh}}{1\,\mathrm{TeV}}\right)^9
\left(\frac{122\,\mathrm{TeV}}{\Lambda}\right)^{10}.
\label{eq:omega-UV9i}
\eeq
For $m_\chi\gg T_{\rm rh}$,
production is Boltzmann suppressed and dominated by
invariant energies near $\sqrt{s}=3m_\chi$.
In this limit, the threshold cross section in
Eq.~\eqref{eq:thr-xsec} becomes
\beq
\sigma_q^{(9)}(s)\simeq
\frac{\sqrt{3}\,Q_q^2N_f(N_f^2-1)}
{55296\pi^6N_c^{\rm SM}\Lambda^{10}}\,
m_\chi^4(\sqrt{s}-3m_\chi)^4.
\eeq

Using the corresponding threshold yield in
Eq.~\eqref{eq:thrY9}, together with
Eq.~\eqref{eq:Lambda}, and summing over
incoming quark flavors gives
\beq
Y_{q\bar q\rightarrow3\chi}\simeq
\frac{10935\sqrt{15}}{8192\pi^{25/2}}\,
\frac{N_f(N_f^2-1)}
{N_c^{\rm SM}g_{*}\sqrt{g_{*}}}
\left(\sum_q d_qd_{\bar q}Q_q^2\right)
\frac{M_{\rm Pl}m_\chi^9}{\Lambda^{10}}
\Gamma\!\left(-\frac32,\frac{3m_\chi}{T_{\rm rh}}\right),
\label{eq:yield-BSUV9}
\eeq
where $\Gamma(a,z)$ denotes the upper incomplete gamma
function.
For $m_\chi/T_{\rm rh}\gg1$, Eq.~\eqref{eq:yield-BSUV9}
reduces to (see Appendix \ref{app:reaction-density})
\beq
Y_{q\bar q\rightarrow3\chi}\simeq
\frac{1215\sqrt{5}}{8192\pi^{25/2}}\,
\frac{N_f(N_f^2-1)}
{N_c^{\rm SM}g_{*s}\sqrt{g_{*\rho}}}
\left(\sum_q d_qd_{\bar q}Q_q^2\right)
\frac{ M_{\rm Pl}m_\chi^9}{\Lambda^{10}}
\left(\frac{T_{\rm rh}}{m_\chi}\right)^{5/2}
e^{-3m_\chi/T_{\rm rh}}.
\eeq

\vspace{2mm}
\subsection{Explosive Freeze-in}
\label{sec:exp-nine}
\vspace{2mm}

Given that the dimension-seven operator can lead to an exponential
enhancement of the initial dark matter abundance, it is natural to
ask whether a similar phenomenon occurs once the mediator is
integrated out. In this limit the dimension-nine interaction induces
$q\chi\to q\chi\chi$, $\bar q\chi\to\bar q\chi\chi$ and
$q\bar q\chi\to\chi\chi$, as illustrated by the second and third
diagrams in Figure~\ref{fig:dim9-diagrams}. Each forward reaction
increases the total pion number by one.

For a common-temperature pion distribution (see Appendix \ref{sec:explosive-distribution}) and $m_\chi\ll T$, the total
transformation rate per existing pion is derived in
Appendix~\ref{app:tr-nine} and is given by
\beq
\Gamma_{\rm tr}^{(9)}(T)
=\Gamma_{2 \rightarrow 3}^{(9)}+\Gamma_{3 \rightarrow 2}^{(9)}
=\frac{55N_c^{\rm SM}N_f}{\pi^9\Lambda^{10}}
\left(\sum_qQ_q^2\right)T^{11}.
\label{eq:e-rel9}
\eeq

An important distinction from the dimension-seven case is that
both the seed and transformation rates depend on the same factor
$\Lambda^{-10}$. In the relativistic limit, using the seed reaction
density $\gamma_{\rm seed}^{(9)}$ (from Appendix~\ref{app:reaction-density}),
and denoting the entropy density by $s\equiv s_{\rm ent}$, we obtain
\beq
    \frac{s\Gamma_{\rm tr}^{(9)}Y_\chi}
    {3\gamma_{\rm seed}^{(9)}}
    =\frac{11}{3}\frac{Y_\chi}{Y_\chi^{\rm eq}}.
    \label{eq:exp9-rel}
\eeq
Explosive amplification is therefore a small correction when the
abundance remains well below equilibrium.

This differs from the relativistic dimension-seven regime of
Section~\ref{sec:explosive-freezein}, where
$m_{Z'}\ll T$ and the mediator is present in the thermal bath.
The scattering seed $q\bar q\to3\chi$ requires both the
kinetic-mixing interaction and the dark-sector interaction,
whereas the transformation $\chi Z'\to\chi\chi$ involves only
the latter. Consequently,
\beq
    \gamma_{\rm seed}^{(7)}
    \propto
    \frac{\epsilon^2e^2e_B^2}{f_\chi^6}T^{10},
    \qquad {\rm and} \qquad
    \Gamma_{\rm tr}^{(7),\rm rel}
    \propto
    \frac{e_B^2}{f_\chi^6}T^7.
\eeq
Unlike the dimension-nine case, the ratio of seed production
to transformation thus contains an additional
factor
\beq
    \frac{3\gamma_{\rm seed}^{(7)}}
    {s \Gamma_{\rm tr}^{(7),\rm rel}
    Y_\chi^{\rm eq}}
    \propto \epsilon^2e^2,
\eeq
and a small kinetic mixing suppresses the quark scattering
without directly suppressing transformation.
As a result, transformation can dominate production
even when $Y_\chi\ll Y_\chi^{\rm eq}$.
For $m_\chi\gg T_{\rm rh}$ and an incoming dark pion at rest,
the scattering threshold for $q\chi\to q\chi\chi$ is $E_q=3m_\chi/2$.
In contrast, the process $q\bar q\chi\to\chi\chi$ requires a total
energy of only $m_\chi$ from the bath. Thus, in this approximation
the $3\to2$ process dominates the dimension-nine transformation rate
at sufficiently low temperatures despite having three incoming
particles (see Eq.~\eqref{eq:zzz} of
Appendix~\ref{app:tr-nine}).

\begin{figure}[!tb]
    \centering
        \includegraphics[width=0.493\linewidth]{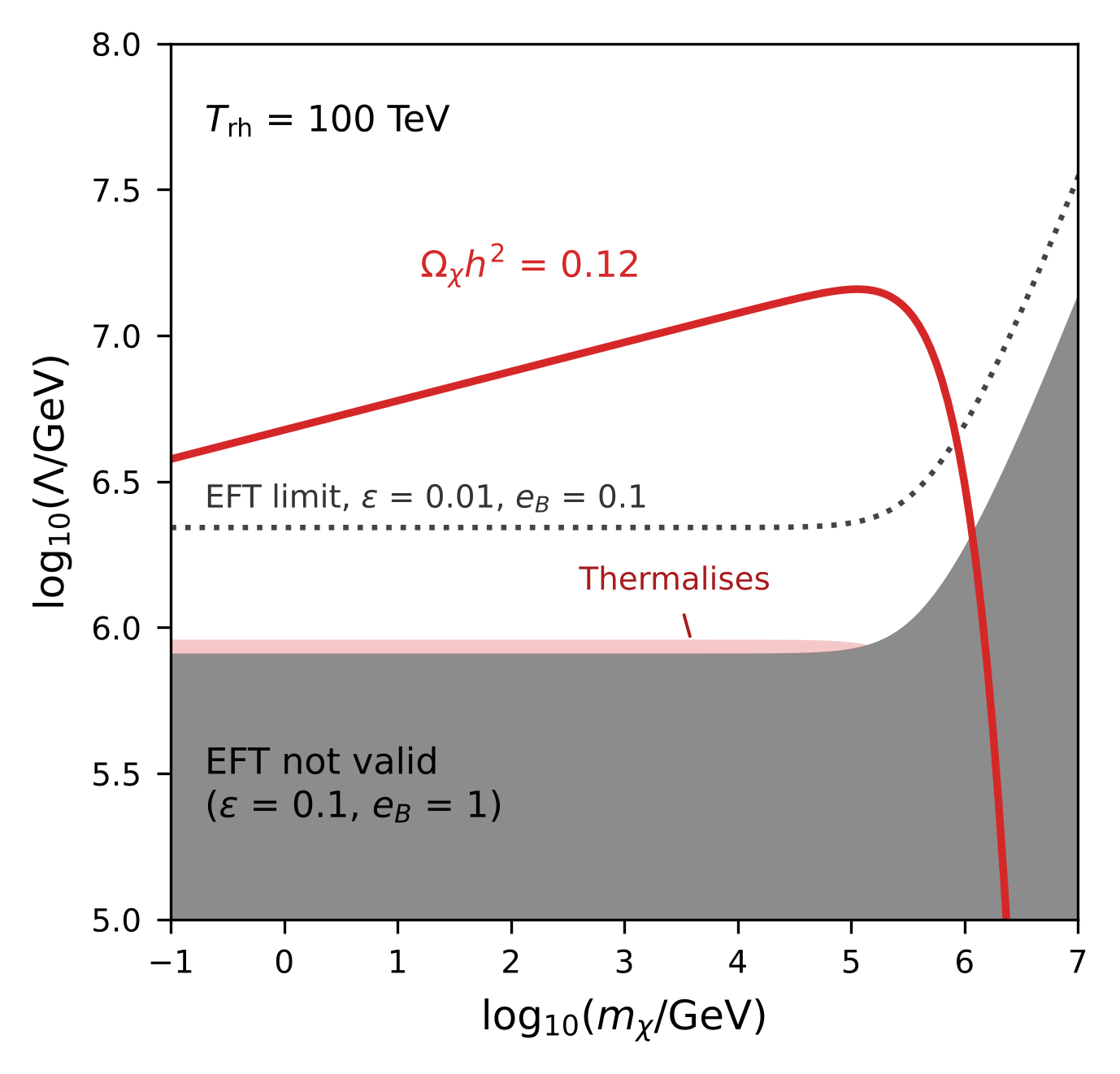}\hfill
        \includegraphics[width=0.493\linewidth]{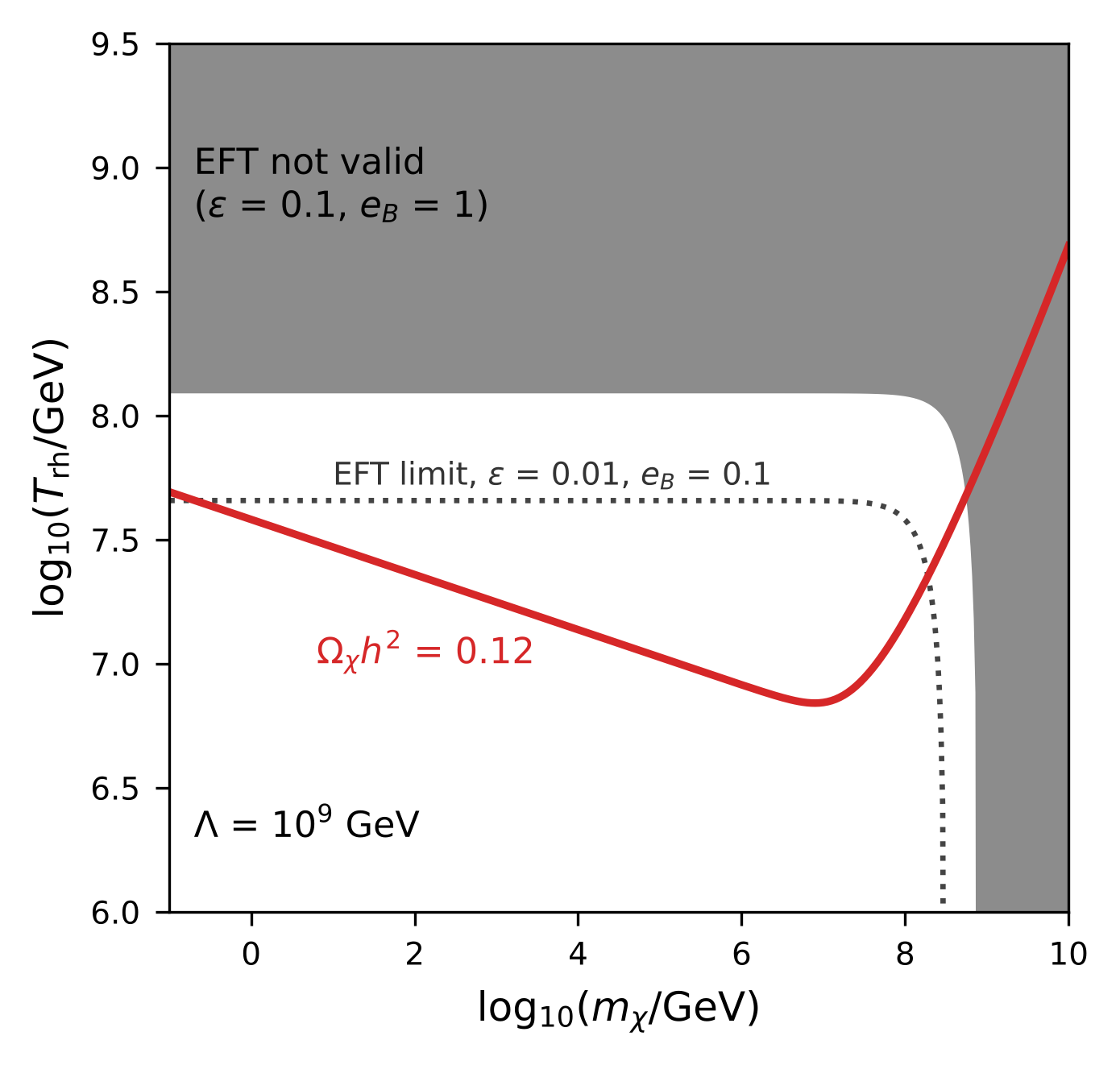}
\vspace{-3mm}    \caption[Freeze-in via the dimension-nine operator.]{\textbf{Freeze-in via the dimension-nine operator.}
    Relic-density contours satisfying $\Omega_\chi h^2\simeq0.12$
    in the $(m_\chi,\Lambda)$ plane for $N_f=2$ at $T_{\rm rh}=100~\mathrm{TeV}$
    (left) and in the $(m_\chi,T_{\rm rh})$ plane at
    $\Lambda=10^9~\mathrm{GeV}$ (right). For $\epsilon=0.01$ and
    $e_B=0.1$, the dimension-nine description holds above the dotted
    line in the left panel and below it in the right panel.
    The grey region shows the corresponding exclusion for
    $\epsilon=0.1$ and $e_B=1$. The light red shading indicates the thermalisation region.}
    \label{fig:dim9}
    \vspace{-3mm} 
\end{figure}

Figure~\ref{fig:dim9} shows the parameter combinations for which
freeze-in through the dimension-nine operator gives the observed
dark matter relic abundance. In the relativistic regime the seed-only
and amplified contours almost coincide, as expected from
Eq.~\eqref{eq:exp9-rel}, and we have not shown them separately.
For $m_\chi\ll T_{\rm rh}$, Eq.~\eqref{eq:yield-UV9i} gives
$T_{\rm rh}\propto m_\chi^{-1/9}$ at fixed $\Lambda$ along the
relic-density contour. The turnover occurs as production becomes
sensitive to the three-pion threshold. In the Boltzmann-suppressed region, the seed yield contains
$e^{-3m_\chi/T_{\rm rh}}$. Maintaining the observed abundance then
requires a smaller $\Lambda$ at fixed reheating temperature, or a larger
reheating temperature at fixed $\Lambda$. As is apparent from
Eq.~\eqref{eq:Lambda}, fixing $\Lambda$ alone does not fix either
$m_{Z'}$ or the cutoff of the pion effective theory. 
The limits shown in Figure~\ref{fig:dim9} require
$\langle\sqrt{s}\rangle<4\pi f_\chi$ and, for
$m_\chi\ll T_{\rm rh}$, we take
$m_{Z'}\gtrsim33\,T_{\rm rh}$ ($40\,T_{\rm rh}$)
for $\epsilon=0.1$ ($0.01$), corresponding approximately
to the boundary at which on-shell $Z'$ production becomes
comparable to production via the dimension-nine operator.
Both requirements strengthen for $m_\chi\gtrsim T_{\rm rh}$.

\subsection{Non-Instantaneous Reheating}
\label{sec:reheating}

Thus far we have assumed instantaneous reheating. For perturbative
reheating during matter domination, $T\propto a^{-3/8}$ and $H\propto T^4$
during the cooling phase \cite{Bernal:2019mhf}. Thus, for a reaction density
$\gamma\propto T^k$, the contribution to the yield at reheating per
logarithmic interval in temperature scales as
\beq
   \left|\frac{dY_{\rm seed}^{\rm reh}}{d\ln T}\right|
   \propto \left(\frac{a}{a_{\rm rh}}\right)^3
   \frac{\gamma}{s_{\rm ent}(T_{\rm rh})H}
   \propto T^{k-12},
\eeq
where $a_{\rm rh}$ is the scale factor at the end of reheating.
In particular, for relativistic dark pions we have $k=10$ and $14$
for scattering via the dimension-seven and dimension-nine operators,
respectively (see Eq.~\eqref{eq:agr}). In the
former case production is dominated by temperatures of order
$T_{\rm rh}$. In the latter case the contribution accumulated
during reheating scales as
\beq
   Y_{\rm seed}^{(9),{\rm reh}}\propto
   \int_{T_{\rm rh}}^{T_{\rm Max}}
   \left(\frac{T}{T_{\rm rh}}\right)^2\frac{dT}{T}
   =\frac{1}{2}\left[\left(\frac{T_{\rm Max}}{T_{\rm rh}}\right)^2-1\right].
\eeq
The dimension-nine yield is therefore enhanced by a factor of order
$(T_{\rm Max}/T_{\rm rh})^2$, in agreement with~\cite{Bernal:2019mhf}, and the
validity conditions of Section~\ref{subsec:dim9} must then be imposed at $T_{\rm Max}$. The
growth exponent in Eq.~(\ref{eq:exp7-rel}) is also sensitive to $T_{\rm Max}$, since
$\Gamma^{(7)}_{\rm tr}/H\propto T^3$ during reheating, so the amplified contours in
Figure~\ref{fig:dim7IR} apply for $T_{\rm Max}\simeq T_{\rm rh}$.

\section{Concluding Remarks}
\label{sec:conclusions}

In this work we have studied a scenario in which dark matter is composed of the dark pions of a confining gauge theory, with the relic abundance established via freeze-in through the topological portal. We have highlighted that this construction is particularly well suited to realizing UV freeze-in via operators of high mass dimension. Specifically, gauging dark baryon number leads to an interaction of mass dimension seven between the dark pions and the associated gauge boson $Z'$, the form of which is fixed by the Skyrme current. Moreover, since the topological portal respects the dark flavour symmetry, the stability of the dark matter follows without the need to impose additional stabilizing symmetries.

Depending on the mass of the $Z'$ relative to the dark pion mass and the highest temperatures of the thermal bath, this setup provides examples of both IR and UV freeze-in. In particular, for $m_{Z'}>3m_\chi$, the decays of a thermal population of $Z'$ bosons can establish the dark matter relic abundance via IR freeze-in. Alternatively, the production of dark pions via $2\to3$ scatterings of Standard Model states provides an example of UV freeze-in, for which the yield scales as $Y_\chi\propto T_{\rm rh}^5$ in the relativistic limit for a light mediator. We have also derived expressions for the dark matter abundance in the Boltzmann-suppressed regime, in which $m_\chi>T_{\rm rh}$, highlighting the impact of the three-pion production threshold.

A further interesting feature of the topological portal is that the same operator responsible for the initial production of dark pions can subsequently lead to an exponential enhancement of their abundance. In particular, provided that there is an appreciable population of $Z'$ bosons in the thermal bath, the scattering process $\chi Z'\to\chi\chi$ can be efficient even for very small kinetic mixing, since this process involves only dark sector interactions. The magnitude of this enhancement depends sensitively on the initial production of dark pions, their momentum distribution and the abundance of the $Z'$.

Of particular interest is the case in which the $Z'$ is sufficiently heavy that it can be integrated out, in which case the leading interaction connecting the dark pions to the Standard Model is of mass dimension nine. Interestingly, in this limit we find that the processes responsible for explosive freeze-in give only a small correction to the relativistic freeze-in abundance whilst the dark pions remain far below their equilibrium abundance. On the other hand, the yield exhibits a particularly strong dependence on the reheating temperature, scaling as $Y_\chi\propto T_{\rm rh}^9$ in the instantaneous reheating approximation.

It has previously been highlighted that for portal operators of mass dimension eight and higher, the dark matter abundance established via UV freeze-in can be substantially enhanced if one departs from the instantaneous reheating approximation \cite{Bernal:2019mhf}. However, identifying well-motivated scenarios in which the leading interaction connecting dark matter to the Standard Model is of such high mass dimension is somewhat challenging. From this perspective, we find the topological portal particularly compelling, since the high mass dimension of the portal operator follows directly from the underlying structure of the confining gauge theory. It would be interesting to examine in greater detail the implications of non-instantaneous reheating for topological freeze-in and, in particular, the interplay between the enhanced production of dark pions during reheating and their subsequent exponential amplification.

\subsection*{Acknowledgments.}
This publication was made possible through the support of Grant 63799 from the John Templeton Foundation. The opinions expressed in this publication are those of the author(s) and do not necessarily reflect the views of the John Templeton Foundation. J.U.~is grateful to New College, Queen's College, and the Rudolf Peierls Centre for their hospitality.
Claude/Codex aided in the analysis. As this work was being completed, \cite{Noether:2026npd} appeared, which partially overlaps with our results.

\appendix
\section{Cross sections, reaction densities, and decay widths}
\label{ApA}

In this appendix we derive the cross sections, reaction densities and decay widths relevant to the production of dark pions via the topological portal.

\subsection{Cross section for \texorpdfstring{$q\bar q\to3\chi$}
{qqbar to three dark pions}}
\label{app:qqbar-3chi}

We consider
$q(p_1)\bar q(p_2)\to\chi^a(k_1)\chi^b(k_2)\chi^c(k_3)$,
neglecting the initial quark masses and taking degenerate dark-pion
masses $k_i^2=m_\chi^2$. We use the electromagnetic portal
$g_q=\epsilon eQ_q$ and the vertex normalization
$C_\chi=e_B/(2\pi^2f_\chi^3)$ defined in the main text.
The amplitude is
\beq
    \mathcal M_{abc}^{ij}
    =
    \delta^{ij}
    \frac{g_q C_\chi f^{abc}}
    {s-m_{Z'}^2+i m_{Z'}\Gamma_{Z'}}
    \bar v(p_2)\gamma_\mu u(p_1) A^\mu,
    \qquad
    A^\mu=\epsilon^{\mu\nu\rho\sigma}
    k_{1\nu}k_{2\rho}k_{3\sigma}.
\eeq
Here $s=(p_1+p_2)^2$ and $i,j$ are QCD color indices.
Since $(p_1+p_2)_\mu A^\mu=0$, the longitudinal part of the
mediator propagator does not contribute.

Averaging over initial spins and colors gives
\beq
    {|\mathcal M_{abc}|^2}
    =
    \frac{g_q^2 C_\chi^2(f^{abc})^2}
    {N_c^{\rm SM}D(s)}
    L_{\mu\nu}A^\mu A^\nu,
\eeq
with
\beq
        L_{\mu\nu}
        &=p_{1\mu}p_{2\nu}+p_{1\nu}p_{2\mu}
          -\frac{s}{2}g_{\mu\nu},\\
        D(s)&=(s-m_{Z'}^2)^2+m_{Z'}^2\Gamma_{Z'}^2,
\eeq
where $N_c^{\rm SM}=3$ denotes the number of ordinary QCD colors.
In the center-of-mass frame, $A^0=0$. Averaging over the overall
orientation of the final momenta therefore yields
$\langle A^iA^j\rangle_{\rm orient}
=\delta^{ij}\Delta_3/3$, with $\Delta_3=-A_\mu A^\mu$, and hence
\beq
    \left\langle
    {|\mathcal M_{abc}|^2}
    \right\rangle_{\rm orient}
    =
    \frac{g_q^2 C_\chi^2(f^{abc})^2}
    {3N_c^{\rm SM}D(s)}\,s\Delta_3.
\eeq

We use the invariant three-body phase-space parametrization of \cite{BycklingKajantie}. Introducing $u=(k_1+k_2)^2$ and $v=(k_2+k_3)^2$, the Gram
determinant and the phase-space measure integrated over overall
orientations are
\beq
    \Delta_3
    =\det(k_i\cdot k_j)
    =\frac{uv(s+3m_\chi^2-u-v)-m_\chi^2(s-m_\chi^2)^2}{4},
    \qquad
    d\Phi_3^{\rm red}=\frac{du\,dv}{128\pi^3s}.
    \label{eq:app-qq-dalitz}
\eeq
The physical region is
\beq
    4m_\chi^2\leq u\leq(\sqrt{s}-m_\chi)^2,
    \qquad
    v_\pm=\frac{s-u+3m_\chi^2}{2}
    \pm\frac{\sqrt{\lambda(s,u,m_\chi^2)
                          \lambda(u,m_\chi^2,m_\chi^2)}}{2u},
\eeq
with $v_-\leq v\leq v_+$ and
$\lambda(x,y,z)=x^2+y^2+z^2-2xy-2xz-2yz$.
The inner integral can be performed analytically:
\beq
    \int_{v_-}^{v_+}dv\,\Delta_3
    =
    \frac{\left[
    \lambda(s,u,m_\chi^2)\lambda(u,m_\chi^2,m_\chi^2)
    \right]^{3/2}}{24u^2}.
\eeq

The inclusive dark-flavor factor is
$\mathcal G_\chi\equiv
\frac{1}{3!}\sum_{a,b,c}(f^{abc})^2=N_f(N_f^2-1)/6$;
the factorial removes the permutations of each physical final
channel in the ordered flavor sum.
Using the massless initial-state flux $2s$, we obtain
\beq
    \sigma_{q\bar q\to3\chi}(s)
    =
    \frac{\epsilon^2e^2Q_q^2C_\chi^2\mathcal G_\chi}
    {18432\pi^3N_c^{\rm SM}sD(s)}
    \int_{4m_\chi^2}^{(\sqrt{s}-m_\chi)^2}
    du\,
    \frac{\left[
    \lambda(s,u,m_\chi^2)\lambda(u,m_\chi^2,m_\chi^2)
    \right]^{3/2}}{u^2}.
    \label{eq:app-qq-xsec}
\eeq
This expression is for one incoming quark flavor, summed over
physical dark-pion final states, and vanishes for $s<9m_\chi^2$.

For $m_\chi^2\ll s$, the weighted Dalitz integral becomes
$\int du\,dv\,\Delta_3=s^5/480$, giving
\beq
    \sigma_{q\bar q\to3\chi}(s)
    \simeq
    \frac{\epsilon^2e^2e_B^2Q_q^2N_f(N_f^2-1)}
    {8847360\pi^7N_c^{\rm SM}f_\chi^6}
    \frac{s^4}{(s-m_{Z'}^2)^2+m_{Z'}^2\Gamma_{Z'}^2}.
    \label{eq:app-qq-xsec-rel}
\eeq
Away from the resonance and neglecting the width, this scales
as $s^2$ for $s\gg m_{Z'}^2$, and as $s^4/m_{Z'}^4$ for
$s\ll m_{Z'}^2$.

For Boltzmann-suppressed production, the dominant invariant energies satisfy
$0<\sqrt{s}-3m_\chi\ll m_\chi$. The massless approximation in
Eq.~\eqref{eq:app-qq-xsec-rel} is therefore inappropriate. To expand the exact phase-space
integral in Eq.~\eqref{eq:app-qq-xsec}, set $\sqrt{u}=2m_\chi+\omega$, where
$0\leq\omega\leq\sqrt{s}-3m_\chi$. To leading order,
\beq
\lambda(s,u,m_\chi^2)
&\simeq48m_\chi^3(\sqrt{s}-3m_\chi-\omega),
\\
\lambda(u,m_\chi^2,m_\chi^2)
&\simeq16m_\chi^3\omega,
\qquad du\simeq4m_\chi\,d\omega,
\qquad u^2\simeq16m_\chi^4.
\eeq
Consequently,
\beq\notag
\int_{4m_\chi^2}^{(\sqrt{s}-m_\chi)^2}du\,
\frac{[\lambda(s,u,m_\chi^2)\lambda(u,m_\chi^2,m_\chi^2)]^{3/2}}{u^2}
&\qquad\simeq3072\sqrt{3}\,m_\chi^6
\int_0^{\sqrt{s}-3m_\chi}d\omega\,
[\omega(\sqrt{s}-3m_\chi-\omega)]^{3/2}
\\
&\qquad=3072\sqrt{3}\,m_\chi^6(\sqrt{s}-3m_\chi)^4
\frac{\Gamma(5/2)^2}{\Gamma(5)}
\\
&\qquad=72\sqrt{3}\,\pi m_\chi^6(\sqrt{s}-3m_\chi)^4.
\eeq
Substituting this result into Eq.~\eqref{eq:app-qq-xsec}, and evaluating the
prefactors at $s=9m_\chi^2$, gives
\beq
\sigma_{q\bar q\to3\chi}(s)\simeq
\frac{\sqrt{3}\,\epsilon^2e^2Q_q^2C_\chi^2 \mathcal G_\chi m_\chi^4}
{2304\pi^2N_c^{\rm SM}D(9m_\chi^2)}
(\sqrt{s}-3m_\chi)^4.
\label{eq:thr-xsec}
\eeq
Using $C_\chi=e_B/(2\pi^2f_\chi^3)$ and
$\mathcal G_\chi=N_f(N_f^2-1)/6$, the light- and heavy-mediator limits are
\beq
\sigma_{q\bar{q}\rightarrow3\chi}(s)\simeq
\begin{cases}
\displaystyle
\frac{\sqrt{3}\,\epsilon^2e^2e_B^2Q_q^2N_f(N_f^2-1)}
{4478976\pi^6N_c^{\rm SM}f_\chi^6}
(\sqrt{s}-3m_\chi)^4,
& m_{Z'}\ll m_\chi,
\\[1.5em]
\displaystyle
\frac{\sqrt{3}\,\epsilon^2e^2e_B^2Q_q^2N_f(N_f^2-1)}
{55296\pi^6N_c^{\rm SM}f_\chi^6m_{Z'}^4}
m_\chi^4(\sqrt{s}-3m_\chi)^4,
& m_{Z'}\gg3m_\chi.
\end{cases}
\eeq
Both expressions vanish at threshold as the fourth power of the excess
energy.

\subsection{Reaction density and scattering yield}
\label{app:reaction-density}

We use Maxwell-Boltzmann distributions for the bath particles and
neglect inverse reactions in the
dilute freeze-in limit. For one massless incoming quark flavor
\beq
    \gamma_q(T)
    =d_q d_{\bar q}
    \int\frac{d^3p_1}{(2\pi)^3}
        \frac{d^3p_2}{(2\pi)^3}
    e^{-(E_1+E_2)/T}
    \sigma_{q\bar q\to3\chi}(s)\,v_{\rm M},
    \qquad
    v_{\rm M}=\frac{p_1\cdot p_2}{E_1E_2},
    \label{eq:agd}
\eeq
where $d_q=d_{\bar q}=2N_c^{\rm SM}$ count the initial spin and
color states. These factors restore the thermal state sums because
the cross section in Appendix~\ref{app:qqbar-3chi} is averaged over
initial spins and colors. There is no initial-state factor of
$1/2$, since $q$ and $\bar q$ are distinct.

Integrating over the total momentum of the incoming pair gives~\cite{GondoloGelmini}
\beq
    \gamma_q(T)
    =\frac{d_qd_{\bar q}T}{32\pi^4}
    \int_{9m_\chi^2}^{\infty}ds\,
    s^{3/2}\sigma_{q\bar q\to3\chi}(s)
    K_1\!\left(\frac{\sqrt{s}}{T}\right).
    \label{eq:ags}
\eeq
Equation~\eqref{eq:ags}, with the full cross section
in Eq.~\eqref{eq:app-qq-xsec}, also applies in the
Boltzmann-suppressed regime. The relativistic cross section can not
be used to approximate the threshold behavior in that regime.

For the relativistic, non-resonant limits, we define
\beq
    a_q\equiv
    \frac{\epsilon^2e^2e_B^2Q_q^2N_f(N_f^2-1)}
    {8847360\pi^7N_c^{\rm SM}f_\chi^6},
    \qquad
    \sigma_q^{(7)}\simeq a_qs^2,
    \qquad
    \sigma_q^{(9)}\simeq\frac{a_q}{m_{Z'}^4}s^4.
\eeq
The first limit requires $m_\chi^2,m_{Z'}^2\ll s$ (dim-7 operator), while the second
requires $m_\chi^2\ll s\ll m_{Z'}^2$ (dim-9 operator). In both limits the dominant collision energies must remain within the pion effective theory.
Setting $z=\sqrt{s}/T$ and using
\beq
    \int_0^\infty dz\,z^nK_1(z)
    =2^{n-1}\Gamma\!\left(\frac n2\right)
              \Gamma\!\left(\frac{n+2}{2}\right),
    \qquad n>0,
\eeq
gives
\beq
    \gamma_q^{(7)}(T)
    &\simeq\frac{1152\,d_qd_{\bar q}a_q}{\pi^4}T^{10},
  \\
    \gamma_q^{(9)}(T)
    &\simeq\frac{11059200\,d_qd_{\bar q}a_q}
    {\pi^4m_{Z'}^4}T^{14}.
    \label{eq:agr}
\eeq
Here the relevant Bessel moments are $18432$ and $176947200$,
respectively. The total scattering reaction density is
$\gamma_{\rm scatt}=\sum_q\gamma_q$, with the sum over the quark
flavors included in the bath treatment.

Each event produces three pions, so the scattering contribution to
the total pion number density is
\beq
    \left.\left(\dot n_\chi+3Hn_\chi\right)\right|_{\rm scatt}
    =3\sum_q\gamma_q.
\eeq
For instantaneous reheating followed by radiation domination and entropy conservation, take $g_{*s}$ and $g_{*\rho}$ to be constant
over the production interval and write
\beq
    s_{\rm ent}(T)=\frac{2\pi^2}{45}g_{*s}T^3,
    \qquad
    H(T)=\sqrt{\frac{\pi^2g_{*\rho}}{90}}
          \frac{T^2}{ M_{\rm Pl}},
    \label{eq:app-cos}
\eeq
where $M_{\rm Pl}$ is the reduced Planck mass. For vanishing initial abundance,
\beq
    Y_\chi^{\rm scatt}(T)
    =3\sum_q\int_T^{T_{\rm rh}}dT'\,
    \frac{\gamma_q(T')}{s_{\rm ent}(T')H(T')T'}.
    \label{eq:app-syi}
\eeq
Thus the asymptotic yield from one quark flavor for the mass dimension seven case is
\beq
    Y_{\chi,q}^{(7)}
    &\simeq
    \frac{27\sqrt{10}}{5120\pi^{14}}
    \frac{d_qd_{\bar q}\epsilon^2e^2e_B^2Q_q^2N_f(N_f^2-1)}
    {N_c^{\rm SM}g_{*s}\sqrt{g_{*\rho}}}
    \frac{ M_{\rm Pl}T_{\rm rh}^5}{f_\chi^6},
    \label{eq:appendix-UV7-yield}
    \eeq
    and for the dimension nine case one has
    \beq
    Y_{\chi,q}^{(9)}
    &\simeq
    \frac{225\sqrt{10}}{8\pi^{14}}
    \frac{d_qd_{\bar q}\epsilon^2e^2e_B^2Q_q^2N_f(N_f^2-1)}
    {N_c^{\rm SM}g_{*s}\sqrt{g_{*\rho}}}
    \frac{ M_{\rm Pl}T_{\rm rh}^9}
    {f_\chi^6m_{Z'}^4}.
   \label{eq:appendix-UV9-yield}
\eeq
These expressions describe the non-resonant UV contribution
and assume that the indicated propagator limit holds over the
dominant part of the thermal integral.

For $T\ll m_\chi$, insert Eq.~\eqref{eq:thr-xsec} into
Eq.~\eqref{eq:ags}. Changing integration variable from $s$ to $\sqrt{s}$ gives
$ds=2\sqrt{s}\,d\sqrt{s}$, while
\beq
K_1\!\left(\frac{\sqrt{s}}{T}\right)
\simeq\sqrt{\frac{\pi T}{2\sqrt{s}}}
 e^{-\sqrt{s}/T}.
\eeq
Evaluating the smooth factors at $\sqrt{s}=3m_\chi$ therefore yields
\beq
\gamma_q(T)
\simeq
\frac{d_qd_{\bar q}}{16\sqrt{2}\pi^{7/2}} &
(3m_\chi)^{7/2}T^{3/2}
\frac{\sqrt{3}\,\epsilon^2e^2Q_q^2C_\chi^2\mathcal G_\chi m_\chi^4}
{2304\pi^2N_c^{\rm SM}D(9m_\chi^2)}
\\
&\qquad\times e^{-3m_\chi/T}
\int_{3m_\chi}^{\infty}d\sqrt{s}\,
(\sqrt{s}-3m_\chi)^4
 e^{-(\sqrt{s}-3m_\chi)/T}.
\eeq
The remaining integral is $\Gamma(5)T^5=24T^5$. Hence
\beq
\gamma_q(T)\simeq
\frac{9\sqrt{2}\,d_qd_{\bar q}\epsilon^2e^2e_B^2Q_q^2N_f(N_f^2-1)}
{8192\pi^{19/2}N_c^{\rm SM}f_\chi^6D(9m_\chi^2)}
 m_\chi^{15/2}T^{13/2}e^{-3m_\chi/T}.
\eeq
This is an event reaction density, as in Eq.~\eqref{eq:agd}. The factor of three
for the produced pions is included only in the number-density equation.
In particular, for mass dimension seven one has
\beq
\gamma_q^{(7)}(T)&\simeq
\frac{\sqrt{2}\,d_qd_{\bar q}\epsilon^2e^2e_B^2Q_q^2N_f(N_f^2-1)}
{73728\pi^{19/2}N_c^{\rm SM}f_\chi^6}
 m_\chi^{7/2}T^{13/2}e^{-3m_\chi/T},
\eeq
and for mass dimension nine 
\beq
\gamma_q^{(9)}(T)&\simeq
\frac{9\sqrt{2}\,d_qd_{\bar q}\epsilon^2e^2e_B^2Q_q^2N_f(N_f^2-1)}
{8192\pi^{19/2}N_c^{\rm SM}f_\chi^6m_{Z'}^4}
 m_\chi^{15/2}T^{13/2}e^{-3m_\chi/T}.
\eeq

Using the entropy density from Eq.~\eqref{eq:app-cos},
\beq
\frac{1}{s_{\rm ent}(T)H(T)T}
=\frac{135\sqrt{10}\, M_{\rm Pl}}
{2\pi^3g_{*s}\sqrt{g_{*\rho}}}\,T^{-6}.
\eeq
The relevant temperature integral is
\beq
\int_0^{T_{\rm rh}}dT\,T^{1/2}e^{-3m_\chi/T}
&=(3m_\chi)^{3/2}
\int_{3m_\chi/T_{\rm rh}}^\infty dz\,z^{-5/2}e^{-z}
\\
&=(3m_\chi)^{3/2}
\Gamma\!\left(-\frac32,\frac{3m_\chi}{T_{\rm rh}}\right),
\eeq
where $\Gamma(a,z)$ denotes the upper incomplete gamma function.
Combining this integral with the factor of three in Eq.~\eqref{eq:app-syi}, the
late-time yield from one incoming quark flavor is
\beq
Y_{\chi,q}\simeq
\frac{10935\sqrt{15}\,d_qd_{\bar q}\epsilon^2e^2e_B^2Q_q^2N_f(N_f^2-1)}
{8192\pi^{25/2}N_c^{\rm SM}g_{*s}\sqrt{g_{*\rho}}}
\frac{ M_{\rm Pl}m_\chi^9}
{f_\chi^6D(9m_\chi^2)}
\Gamma\!\left(-\frac32,\frac{3m_\chi}{T_{\rm rh}}\right).
\eeq
For $m_\chi\gg m_{Z'},T_{\rm rh}$, $D(9m_\chi^2)\simeq81m_\chi^4$, giving
\beq
Y_{\chi,q}^{(7)}\simeq
\frac{135\sqrt{15}\,d_qd_{\bar q}\epsilon^2e^2e_B^2Q_q^2N_f(N_f^2-1)}
{8192\pi^{25/2}N_c^{\rm SM}g_{*s}\sqrt{g_{*\rho}}}
\frac{ M_{\rm Pl}m_\chi^5}{f_\chi^6}
\Gamma\!\left(-\frac32,\frac{3m_\chi}{T_{\rm rh}}\right).
\label{eq:thrY7}
\eeq
For $m_{Z'}\gg3m_\chi\gg T_{\rm rh}$, $D(9m_\chi^2)\simeq m_{Z'}^4$, giving
\beq
Y_{\chi,q}^{(9)}\simeq
\frac{10935\sqrt{15}\,d_qd_{\bar q}\epsilon^2e^2e_B^2Q_q^2N_f(N_f^2-1)}
{8192\pi^{25/2}N_c^{\rm SM}g_{*s}\sqrt{g_{*\rho}}}
\frac{ M_{\rm Pl}m_\chi^9}{f_\chi^6m_{Z'}^4}
\Gamma\!\left(-\frac32,\frac{3m_\chi}{T_{\rm rh}}\right).
\label{eq:thrY9}
\eeq
The explicit portal parameters in the dimension-nine result follow
Eq.~\eqref{eq:appendix-UV9-yield}.

For $3m_\chi/T_{\rm rh}\gg1$, the incomplete gamma function satisfies
\beq
\Gamma\!\left(-\frac32,\frac{3m_\chi}{T_{\rm rh}}\right)
\simeq
\left(\frac{3m_\chi}{T_{\rm rh}}\right)^{-5/2}
 e^{-3m_\chi/T_{\rm rh}}
\left[1-\frac{5T_{\rm rh}}{6m_\chi}
+\mathcal O\!\left(\frac{T_{\rm rh}^2}{m_\chi^2}\right)\right].
\eeq
Keeping the leading term, the Boltzmann-suppressed yields are for mass dimension seven
\beq
Y_{\chi,q}^{(7)}&\simeq
\frac{15\sqrt{5}\,d_qd_{\bar q}\epsilon^2e^2e_B^2Q_q^2N_f(N_f^2-1)}
{8192\pi^{25/2}N_c^{\rm SM}g_{*s}\sqrt{g_{*\rho}}}
\frac{ M_{\rm Pl}m_\chi^5}{f_\chi^6}
\left(\frac{T_{\rm rh}}{m_\chi}\right)^{5/2}
 e^{-3m_\chi/T_{\rm rh}},
\label{eq:thrY7a}
\eeq
and for mass dimension nine
\beq
Y_{\chi,q}^{(9)}&\simeq
\frac{1215\sqrt{5}\,d_qd_{\bar q}\epsilon^2e^2e_B^2Q_q^2N_f(N_f^2-1)}
{8192\pi^{25/2}N_c^{\rm SM}g_{*s}\sqrt{g_{*\rho}}}
\frac{ M_{\rm Pl}m_\chi^9}{f_\chi^6m_{Z'}^4}
\left(\frac{T_{\rm rh}}{m_\chi}\right)^{5/2}
 e^{-3m_\chi/T_{\rm rh}}.
\label{eq:thrY9a}
\eeq

\subsection{Decay width and decay production}
\label{app:zprime-decay}

For $Z'(P)\to\chi^a(k_1)\chi^b(k_2)\chi^c(k_3)$, let
$m_{Z'}>3m_\chi$. Using $C_\chi$, $A^\mu$ and
$\Delta_3$ defined in Appendix~\ref{app:qqbar-3chi}, the amplitude
for polarization $r$ is
\beq
    \mathcal M^{(r)}_{abc}
    =C_\chi f^{abc}\varepsilon_\mu^{(r)}(P)A^\mu.
\eeq
Since $P_\mu A^\mu=0$, the polarization sum gives
\beq
    {|\mathcal M_{abc}|^2}
    =\frac{C_\chi^2(f^{abc})^2}{3}
      \left(-g_{\mu\nu}+\frac{P_\mu P_\nu}{m_{Z'}^2}\right)
      A^\mu A^\nu
    =\frac{C_\chi^2(f^{abc})^2}{3}\Delta_3.
\eeq
The factor $1/3$ averages over the three polarizations of a single
unpolarized parent. It does not count the parent abundance.

Using $d\Gamma=(2m_{Z'})^{-1}{|\mathcal M|^2}d\Phi_3$,
the Dalitz measure in Eq.~\eqref{eq:app-qq-dalitz}, and the same
physical flavor factor $\mathcal G_\chi=N_f(N_f^2-1)/6$, we obtain
\beq
    \Gamma_{3\chi}
    \equiv\Gamma_{Z'\to3\chi}
    &=\frac{C_\chi^2\mathcal G_\chi}{768\pi^3m_{Z'}^3}
       \int du\,dv\,\Delta_3
    \\
    &=\frac{C_\chi^2\mathcal G_\chi}{18432\pi^3m_{Z'}^3}
    \int_{4m_\chi^2}^{(m_{Z'}-m_\chi)^2}du\,
    \frac{\left[
       \lambda(m_{Z'}^2,u,m_\chi^2)\lambda(u,m_\chi^2,m_\chi^2)
    \right]^{3/2}}{u^2}.
\eeq
The width vanishes for $m_{Z'}\leq3m_\chi$. In the massless-pion limit,
$\int du\,dv\,\Delta_3=m_{Z'}^{10}/480$, and hence
\beq
    \Gamma_{3\chi}^{(0)}
    =\frac{N_f(N_f^2-1)}{8847360\pi^7}
      \frac{e_B^2m_{Z'}^7}{f_\chi^6}.
\eeq
This is the dark partial width; the total width in the mediator
propagator also includes its visible decay channels.

For a thermal mediator with $g_{Z'}=3$, the decay reaction density is
\beq
    \gamma_D(T)
    &=g_{Z'}\int\frac{d^3p}{(2\pi)^3}
      e^{-E/T}\frac{m_{Z'}}{E}\Gamma_{3\chi}
    \\
    &=\frac{g_{Z'}m_{Z'}^2T}{2\pi^2}
      K_1(m_{Z'}/T)\Gamma_{3\chi}
     =n_{Z'}^{\rm eq}
       \frac{K_1(m_{Z'}/T)}{K_2(m_{Z'}/T)}\Gamma_{3\chi},
\eeq
where $E=\sqrt{p^2+m_{Z'}^2}$ and
$n_{Z'}^{\rm eq}=g_{Z'}m_{Z'}^2TK_2(m_{Z'}/T)/(2\pi^2)$.
The factor $m_{Z'}/E$ accounts for time dilation. The momentum integral
uses $\int_0^\infty dp\,p^2e^{-E/T}/E=m_{Z'}TK_1(m_{Z'}/T)$.
Then using
Eq.~\eqref{eq:app-cos} and defining $z=m_{Z'}/T$ one has
\beq
    \frac{dY_\chi^D}{dz}
    =\frac{3\gamma_D}{s_{\rm ent}Hz}
    =\frac{405\sqrt{10}\,g_{Z'}}
           {4\pi^5g_{*s}\sqrt{g_{*\rho}}}
      \frac{ M_{\rm Pl}\Gamma_{3\chi}}{m_{Z'}^2}
      z^3K_1(z).
\eeq
For an initially empty dark sector, the asymptotic yield is therefore
\beq
    Y_\chi^D(\infty)
    =\frac{405\sqrt{10}\,g_{Z'}}
           {4\pi^5g_{*s}\sqrt{g_{*\rho}}}
      \frac{ M_{\rm Pl}\Gamma_{3\chi}}{m_{Z'}^2}
      \int_{m_{Z'}/T_{\rm rh}}^\infty dz\,z^3K_1(z).
\eeq
For $T_{\rm rh}\gg m_{Z'}$, the integral approaches $3\pi/2$, giving
the usual infrared decay freeze-in result~\cite{Hall:2009bx}, with
three dark pions produced per decay
\beq
    Y_\chi^D(\infty)
    &\simeq
    \frac{1215\sqrt{10}\,g_{Z'}}
         {8\pi^4g_{*s}\sqrt{g_{*\rho}}}
    \frac{ M_{\rm Pl}\Gamma_{3\chi}}{m_{Z'}^2}
    \\
    &\simeq
    \frac{27\sqrt{10}\,N_f(N_f^2-1)}
         {524288\pi^{11}g_{*s}\sqrt{g_{*\rho}}}
    \frac{e_B^2 M_{\rm Pl}m_{Z'}^5}{f_\chi^6}.
\eeq
In the second line we have used that the $Z'$ has
$g_{Z'}=3$ internal degrees of freedom and assumed
$m_\chi\ll m_{Z'}$. 
The mediator is assumed to remain in equilibrium throughout the
production epoch.

\section{Transformation Rates for Explosive Freeze-in}
\label{app:transformation}

In this appendix we discuss the momentum distribution of the dark pions and derive the transformation rates relevant to explosive freeze-in via the dimension-seven and dimension-nine operators.

\subsection{Momentum distribution of the dark pions}
\label{sec:explosive-distribution}

In Sections~\ref{sec:explosive-freezein} and~\ref{sec:exp-nine}
the transformation rates depend on the momentum distribution of
the dark pions. The mean energy of the injected pions can be obtained directly from
the temperature dependence of the seed reaction density. For
$q\bar q\to3\chi$, Maxwell-Boltzmann distributions for the incoming
particles give
\beq
    \gamma_{\rm scatt}(T)
    =
    \int d\Phi_{2\to3}\,
    |\mathcal M|^2
    e^{-(E_q+E_{\bar q})/T},
\eeq
where $d\Phi_{2\to3}$ includes the initial- and final-state phase-space
measures and the energy-momentum conserving delta function. We neglect final-state statistical
factors and hold masses and couplings fixed, so that the temperature
dependence of the integrand enters through the incoming distributions.
Differentiating therefore gives
\beq
    T^2\frac{d\gamma_{\rm scatt}}{dT}
    =
    \int d\Phi_{2\to3}\,
    |\mathcal M|^2
    (E_q+E_{\bar q})
    e^{-(E_q+E_{\bar q})/T}.
\eeq
The right-hand side is the energy injected per unit volume and time,
since energy conservation requires
$E_q+E_{\bar q}=E_{\chi,1}+E_{\chi,2}+E_{\chi,3}$ in each event.
Dividing by the pion production rate, $3\gamma_{\rm scatt}$,
then gives the mean energy per injected pion,
\beq
    \langle E_\chi\rangle_{\rm inj}
    =
    \frac{T^2}{3\gamma_{\rm scatt}}
    \frac{d\gamma_{\rm scatt}}{dT}
    =
    \frac{T^2}{3}\frac{d\ln\gamma_{\rm scatt}}{dT}.
    \label{eq:exp-injection-energy}
\eeq

In particular, a reaction density $\gamma_{\rm scatt}\propto T^k$
gives $\langle E_\chi\rangle_{\rm inj}=kT/3$. Using the relativistic
reaction densities in Appendix~\ref{app:reaction-density}, we obtain
\beq
    \langle E_\chi\rangle_{\rm inj}\simeq
    \begin{cases}
        10T/3,&\text{dimension-7},\\
        14T/3,&\text{dimension-9}.
    \end{cases}
\eeq
Thus the characteristic injection energy is proportional to the
visible-sector temperature. After injection, freely propagating
relativistic particles have momenta proportional to $a^{-1}$.
The bath temperature scales in the same way when the entropy
degrees of freedom are constant, so cosmological redshifting
preserves this relation between their characteristic energies.

These observations motivate approximating the relativistic pion
distribution by a Maxwell-Boltzmann shape at the bath temperature,
with its normalization determined independently
\beq
    f_\chi^a(\mathbf p,t)
    =
    z_\chi(t)e^{-E_\chi(\mathbf p)/T},
    \qquad
    z_\chi=\frac{n_\chi}{n_\chi^{\rm eq}},
    \qquad
    n_\chi^{\rm eq}
    =
    (N_f^2-1)\frac{m_\chi^2T}{2\pi^2}K_2(m_\chi/T).
    \label{eq:edr}
\eeq
We do not assume chemical equilibrium, and the small abundance
is encoded in $z_\chi\ll1$. For decay seeds the momentum
distribution can differ appreciably from this form. The importance
of the momentum distribution in semi-production has been discussed
in \cite{Bhatia:2023yux}.

For Boltzmann-suppressed seed production, the threshold calculation in
Appendix~\ref{app:reaction-density} instead gives $\gamma_{\rm scatt}\propto
T^{13/2}e^{-3m_\chi/T}$. Equation~\eqref{eq:exp-injection-energy} then yields
\beq
\langle E_\chi\rangle_{\rm inj}
\simeq m_\chi+\frac{13}{6}T \approx m_\chi,
\qquad T\ll m_\chi.
\eeq
The population is therefore nonrelativistic, with typical velocities of
order $\sqrt{T/m_\chi}$. After injection, freely redshifting nonrelativistic
kinetic energies decrease as $a^{-2}$. We adopt
the cold sector approximation for the dark pions
\beq
f_\chi^a(\mathbf p,t)=
\frac{(2\pi)^3n_\chi(t)}{N_f^2-1}\delta^{(3)}(\mathbf p),
\qquad
\sum_a\int\frac{d^3p}{(2\pi)^3}f_\chi^a=n_\chi.
\label{eq:e-cold}
\eeq
Thus, in this limit we take the incoming dark pions to be at rest.

\subsection{Transformation via the dimension-seven operator}
\label{app:tr-seven}

The flavor-averaged semi-annihilation cross section is \cite{Davighi:2025awm}
\beq
\sigma_{\chi\chi\to\chi Z'}(s)=
\frac{N_f}{N_f^2-1}\frac{e_B^2}{1536\pi^5f_\chi^6}
\frac{\sqrt{s-4m_\chi^2}\,
\lambda^{3/2}(s,m_\chi^2,m_{Z'}^2)}{s^{3/2}},
\eeq
where $\lambda(a,b,c)=a^2+b^2+c^2-2ab-2ac-2bc$.
Microscopic detailed balance, including the event-counting factor $1/2$ for the
initial pion pair in the inverse reaction, implies
\beq
(N_f^2-1)g_{Z'}\lambda(s,m_\chi^2,m_{Z'}^2)
\sigma_{\chi Z'\to\chi\chi}
=\frac{(N_f^2-1)^2}{2}s(s-4m_\chi^2)
\sigma_{\chi\chi\to\chi Z'}.
\eeq

Solving for the transformation cross section gives
\beq
\sigma_{\chi Z'\to\chi\chi}(s)=
\frac{N_fe_B^2}{3072\pi^5g_{Z'}f_\chi^6}
\frac{\lambda^{1/2}(s,m_\chi^2,m_{Z'}^2)
(s-4m_\chi^2)^{3/2}}{\sqrt{s}},
\label{eq:exp7-cross}
\eeq
with $g_{Z'}=3$ and
$s\geq s_{\min}\equiv\max[4m_\chi^2,(m_\chi+m_{Z'})^2]$.

For the common-temperature distribution, the transformation rate per
existing pion can be written directly as
\beq
\Gamma_{\rm tr}^{(7)}(T)
={}&\frac{(N_f^2-1)g_{Z'}T}{32\pi^4n_\chi^{\rm eq}}
\int_{s_{\min}}^\infty ds\,
\frac{\lambda(s,m_\chi^2,m_{Z'}^2)}{\sqrt{s}}
\sigma_{\chi Z'\to\chi\chi}(s)K_1(\sqrt{s}/T).
\eeq
Equivalently, this is $n_{Z'}^{\rm eq}\langle\sigma v\rangle$.
In the relativistic limit,
$\sigma_{\chi Z'\to\chi\chi}\simeq
N_fe_B^2s^2/(3072\pi^5g_{Z'}f_\chi^6)$ and
$n_\chi^{\rm eq}\simeq(N_f^2-1)T^3/\pi^2$. Thus one obtains
the relativistic rate given in Eq.~(\ref{eq:e-rel})

For the cold distribution in Eq.~\eqref{eq:e-cold},
an incoming pion has four-momentum
$(m_\chi,\mathbf0)$, so that
\beq
s=m_\chi^2+m_{Z'}^2+2m_\chi E_{Z'},
\qquad v_{\rm M}=\frac{\sqrt{E_{Z'}^2-m_{Z'}^2}}{E_{Z'}}.
\eeq
Combining the bath momentum measure and the relative velocity gives
\beq
\Gamma_{\rm tr}^{(7),\rm cold}(T)=
\frac{g_{Z'}}{2\pi^2}\int_{E_{Z'}^{\min}}^\infty dE_{Z'}\,
(E_{Z'}^2-m_{Z'}^2)e^{-E_{Z'}/T}
\sigma_{\chi Z'\to\chi\chi}
(m_\chi^2+m_{Z'}^2+2m_\chi E_{Z'}),
\eeq
where
\beq
E_{Z'}^{\min}=\max\!\left[m_{Z'},
\frac{3m_\chi^2-m_{Z'}^2}{2m_\chi}\right].
\eeq
For $T\ll m_\chi$ and $m_{Z'}^2\ll m_\chi T$ we may neglect
$m_{Z'}^2/(2m_\chi)$ in the minimum bath energy.
Writing $E_{Z'}=3m_\chi/2+\delta$, expansion of
Eq.~\eqref{eq:exp7-cross} gives
\beq
\sigma_{\chi Z'\to\chi\chi}\simeq
\frac{\sqrt2N_fC_\chi^2}{256\pi g_{Z'}}
m_\chi^{5/2}\delta^{3/2},
\qquad C_\chi=\frac{e_B}{2\pi^2f_\chi^3}.
\eeq
Using $\int_0^\infty d\delta\,\delta^{3/2}e^{-\delta/T}
=\Gamma(5/2)T^{5/2}$ then yields
\beq
\Gamma_{\rm tr}^{(7),\rm cold}(T)\simeq
\frac{27\sqrt2N_fC_\chi^2}{8192\pi^{5/2}}
m_\chi^{9/2}T^{5/2}e^{-3m_\chi/(2T)}, \qquad T \ll m_\chi.
\eeq

For $m_\chi\gg T_{\rm rh}$, the threshold seed rate in
Appendix~\ref{app:reaction-density} gives $S_{\rm seed}(x)\propto x^{-5/2}e^{-3x}$.
In this case the exponent in Eq.~\eqref{eq:exp-gen} is
\beq
\mathcal{E}_7(x)&\equiv\int_x^\infty dx''\,
\frac{\Gamma_{\rm tr}^{(7),\rm cold}(x'')}{H(x'')x''}
 =\frac{27\sqrt2N_fC_\chi^2 M_{\rm Pl}m_\chi^5}
{8192\pi^{5/2}}
\sqrt{\frac{90}{\pi^2g_{*\rho}}}\sqrt{\frac32}
\Gamma\!\left(-\frac12,\frac{3x}{2}\right).
\label{eq:exp7-cold}
\eeq
For $\mathcal{E}_7(x_{\rm rh})\ll 1$, we recover the Boltzmann-suppressed yield in Eq.~\eqref{eq:yield-BSUV7}.

\subsection{Transformation via the dimension-nine operator}
\label{app:tr-nine}

Consider $q(p)+\chi(P)\to q(p')+\chi(k_1)+\chi(k_2)$ and define
$K=k_1+k_2$, $s=(p+P)^2$, $w=K^2$, and $t=(p-p')^2$.
The amplitude is
\beq
\mathcal M=\frac{Q_qf^{abc}}{2\pi^2\Lambda^5}
[\bar u(p')\gamma_\mu u(p)]
\epsilon^{\mu\nu\rho\sigma}P_\nu k_{1\rho}k_{2\sigma}.
\eeq
The incoming spin average gives
$L^{\mu\nu}=2(p^\mu p'^\nu+p^\nu p'^\mu-g^{\mu\nu}p\cdot p')$.
The incoming color average cancels the outgoing color sum, so no
factor $1/N_c^{\rm SM}$ remains in this scattering cross section.
Averaging over the initial pion and summing over distinct final pairs
gives the flavor factor $N_f/2$.

Writing $A^\mu=\epsilon^{\mu\nu\rho\sigma}P_\nu k_{1\rho}k_{2\sigma}$,
the outgoing-pair angular integral is
\beq
\int d\Phi_2(K;k_1,k_2)A^\mu A^\nu
={}&\frac{\sqrt{1-4m_\chi^2/w}(w-4m_\chi^2)}{96\pi}
\big[-((P\cdot K)^2-m_\chi^2w)g^{\mu\nu}
\\
&-wP^\mu P^\nu-m_\chi^2K^\mu K^\nu
+(P\cdot K)(P^\mu K^\nu+K^\mu P^\nu)\big].
\label{eq:ept9}
\eeq
The contraction of the tensor in brackets with $L_{\mu\nu}$ is
\beq
\mathcal P(s,w,t)=-\frac t2\big[
 m_\chi^4-2m_\chi^2s-2m_\chi^2t+2s^2+2st-2sw
+t^2-2tw+w^2\big].
\eeq
Phase-space factorization therefore gives
\beq
\sigma_{q\chi\to q\chi\chi}(s)
={}&\frac{N_fQ_q^2}{24576\pi^7\Lambda^{10}(s-m_\chi^2)^2}
\int_{4m_\chi^2}^{s}dw\,
\sqrt{1-4m_\chi^2/w}(w-4m_\chi^2)
\\
&~~~~~\times\int_{-(s-m_\chi^2)(s-w)/s}^{0}dt\,\mathcal P(s,w,t).
\eeq
The $t$ integral is polynomial. Its relativistic and threshold limits are
\beq
\sigma_{q\chi\to q\chi\chi}(s)\simeq
\begin{cases}
\displaystyle\frac{N_fQ_q^2s^4}{1105920\pi^7\Lambda^{10}},
&s\gg m_\chi^2,\\[6pt]
\displaystyle\frac{N_fQ_q^2(s-4m_\chi^2)^{9/2}}
{6881280\pi^7\Lambda^{10}m_\chi},
&0<s-4m_\chi^2\ll m_\chi^2.
\end{cases}
\label{eq:qwe}
\eeq

For $m_\chi\ll T$, the common-temperature distribution in
Eq.~\eqref{eq:edr} gives the scattering rate per
existing pion
\beq
\Gamma_{2 \rightarrow 3}^{(9)}(T)
={}&\frac{(N_f^2-1)T}{32\pi^4n_\chi^{\rm eq}}
\sum_q(d_q+d_{\bar q})
\int_{4m_\chi^2}^{\infty}ds\,
\frac{(s-m_\chi^2)^2}{\sqrt{s}}
\sigma_{q\chi\to q\chi\chi}(s)K_1(\sqrt{s}/T).
\eeq
For the $3\rightarrow 2$ process, detailed balance relates the equilibrium forward event
rate to $\chi\chi\to\chi q\bar q$. Integrating the massless quark pair
in the inverse process gives
\beq
\sigma_{\chi\chi\to\chi q\bar q}(s)
={}&\frac{N_c^{\rm SM}N_fQ_q^2}
{18432\pi^7(N_f^2-1)\Lambda^{10}}
\frac{\sqrt{s-4m_\chi^2}}{s^{3/2}}
\int_0^{(\sqrt{s}-m_\chi)^2}dw\,w
\lambda^{3/2}(s,m_\chi^2,w).
\eeq
At $s\gg m_\chi^2$, the integral is $s^5/20$.
The inverse event density has a factor $1/2$ for the initial pion pair,
so the forward $3\to2$ reaction rate per existing pion is
\beq
\Gamma_{3 \rightarrow 2}^{(9)}(T)=
\frac{(N_f^2-1)^2T}{64\pi^4n_\chi^{\rm eq}}
\sum_q\int_{4m_\chi^2}^{\infty}ds\,
\frac{s(s-4m_\chi^2)}{\sqrt{s}}
\sigma_{\chi\chi\to\chi q\bar q}(s)K_1(\sqrt{s}/T).
\eeq
Using $\int_0^\infty dz\,z^{12}K_1(z)=176947200$, we obtain
the total rate in Eq.~\eqref{eq:e-rel9}.

Finally, we discuss the cold transformation rates, being the rates for the $2\to3$ and $3\to2$ processes in the limit $m_\chi\gg T_{\rm rh}$, in which we take the incoming dark pion to be at rest.
For $m_{\chi} \gg T_{\rm rh}$ with the incoming pion at rest, $s=m_\chi^2+2m_\chi E_q$ and the
scattering threshold is $E_q=3m_\chi/2$. Thus
\beq
\Gamma_{2 \rightarrow 3}^{(9), \rm cold}=
\sum_q\frac{d_q+d_{\bar q}}{2\pi^2}
\int_{3m_\chi/2}^{\infty}dE_q\,E_q^2e^{-E_q/T}
\sigma_{q\chi\to q\chi\chi}(m_\chi^2+2m_\chi E_q).
\eeq
Inserting the threshold limit in
Eq.~\eqref{eq:qwe} and using
$\int_0^\infty d\delta\,\delta^{9/2}e^{-\delta/T}
=\Gamma(11/2)T^{11/2}$ gives
\beq
\Gamma_{2 \rightarrow 3}^{(9), \rm cold}\simeq
\frac{81\sqrt2N_c^{\rm SM}N_f}{262144\pi^{17/2}\Lambda^{10}}
\left(\sum_qQ_q^2\right)
m_\chi^{11/2}T^{11/2}e^{-3m_\chi/(2T)}.
\eeq

The process $q\bar q\chi\to\chi\chi$ must be evaluated as a collision
integral with three incoming particles. Let $Q=p_q+p_{\bar q}$,
$\omega=Q^0$, and $u=Q^2$. For the incoming pion at rest, the final
pion pair has invariant mass $S=m_\chi^2+u+2m_\chi\omega$.
The quark-pair phase-space integral of its spin-averaged tensor is
$u(-g^{\mu\nu}+Q^\mu Q^\nu/u)/(24\pi)$.
Restoring the initial spin and color sums gives
$(2N_c^{\rm SM})^2/N_c^{\rm SM}=4N_c^{\rm SM}$.
Combining this tensor with Eq.~\eqref{eq:ept9} gives
\beq
\Gamma_{3 \rightarrow 2}^{(9), \rm cold}(T)
={}&\frac{N_c^{\rm SM}N_fm_\chi}{36864\pi^9\Lambda^{10}}
\left(\sum_qQ_q^2\right)
\int_{m_\chi}^{\infty}d\omega\,e^{-\omega/T}
\\
&\times\int_{\max(0,3m_\chi^2-2m_\chi\omega)}^{\omega^2}du\,
u(\omega^2-u)^{3/2}\frac{(S-4m_\chi^2)^{3/2}}{\sqrt S}.
\eeq
The integration domain first opens at $\omega=m_\chi$, corresponding
to a nearly back-to-back quark pair. Set
$\omega=m_\chi+\delta$ and $u=\omega^2-r$. Near threshold the inner
integral reduces to
\beq
\frac{m_\chi}{2}\int_0^{4m_\chi\delta}dr\,
r^{3/2}(4m_\chi\delta-r)^{3/2}
=3\pi m_\chi^5\delta^4.
\eeq
Since $\int_0^\infty d\delta\,\delta^4e^{-\delta/T}=24T^5$, we obtain
\beq
\Gamma_{3 \rightarrow 2}^{(9), \rm cold}\simeq
\frac{N_c^{\rm SM}N_f}{512\pi^8\Lambda^{10}}
\left(\sum_qQ_q^2\right)m_\chi^6T^5e^{-m_\chi/T}.
\eeq
Consequently,
\beq
\frac{\Gamma_{3 \rightarrow 2}^{(9), \rm cold}}{\Gamma_{2 \rightarrow 3}^{(9), \rm cold}}
\simeq\frac{512\sqrt\pi}{81\sqrt2}
\sqrt{\frac{m_\chi}{T}}e^{m_\chi/(2T)}.
\label{eq:zzz}
\eeq
In this approximation the smaller required bath energy for
$q\bar q\chi\to\chi\chi$ outweighs the polynomial suppression of
the available phase space.

\end{document}